\documentclass[journal,letterpaper]{IEEEtran}
\usepackage{amsmath,amsfonts}
\usepackage{array}
\usepackage{extarrows}
\usepackage{amssymb}
\usepackage[export]{adjustbox}
\usepackage[caption=false,font=footnotesize]{subfig}
\usepackage{textcomp}
\usepackage{stfloats}
\usepackage{url}
\usepackage{graphicx}
\usepackage{makecell}
\usepackage{cite}
\usepackage[table]{xcolor}
\usepackage{booktabs}
\usepackage{tabularx}
\usepackage{threeparttable}

\ifdefined\pdfminorversion
\fi

\title{WiPEM: Physical-Environment-Embedded Learning Model for \\  Spatially Consistent Wireless Channel Multipath Generation}

\author{Junfeng~Deng,~\IEEEmembership{Graduate Student Member,~IEEE}, Ziwei~Huang,~\IEEEmembership{Member,~IEEE}, Zengrui~Han,~\IEEEmembership{Graduate Student Member,~IEEE}, Yuan~Liu,~\IEEEmembership{Member,~IEEE}, and Xuesong~Cai,~\IEEEmembership{Senior Member,~IEEE}%
	\thanks{J. Deng, Z. Huang, Z. Han, and X. Cai are with the State Key Laboratory of Photonics and Communications, School of Electronics, Peking University, Beijing, 100871, P. R. China (email: dengjunfeng26@stu.pku.edu.cn, ziweihuang@pku.edu.cn, zengruihan@stu.pku.edu.cn, xuesong.cai@pku.edu.cn). \emph{(Corresponding author: Xuesong Cai.)}}%
	\thanks{Y. Liu is with the Interdisciplinary Centre for Security, Reliability and Trust (SnT), University of Luxembourg, L-1855 Kirchberg, Luxembourg (email: yuan.liu@uni.lu).}%
}

\begin{document}
	\bstctlcite{bst:author-limit}

	\maketitle

	\begin{abstract}

		Integrated sensing and communications and integrated artificial intelligence and communications for sixth-generation (6G) systems require high-quality spatially consistent channel data with explicit physical-environment embedding. Existing channel models do not fully meet these requirements. We propose a physical-environment-embedded learning model, i.e. WiPEM, in this contribution. The global three-dimensional  map is structured as a graph, and a graph neural network with direction-aware message passing is exploited to extract multipath-relevant environmental features under geometric constraints. A detection transformer-style multipath decoding module is then utilized to handle the variable-cardinality and unordered nature of multipath components.
		Furthermore, we pretrain WiPEM on large-scale simulated data with diverse environments to learn the underlying foundational physical mechanisms. This enables adaption to real-world channels with limited measurement data to bridge the simulation-to-real gap, addressing measurement scarcity and reducing data acquisition overhead in practical deployments. Results show that fine-tuning on the first 30\% of the measurement trajectory approaches the in-sample performance of training from scratch on the full trajectory, achieving mean cosine similarities of 0.971 and 0.857 for power delay profiles (PDPs) and power angular spectra (PAS), respectively. These results demonstrate the effectiveness of WiPEM and the training strategy in generating spatially consistent channel multipath parameters in reality.

	\end{abstract}

	\begin{IEEEkeywords}

		Channel multipath generation, physical-environment-embedding, direction-aware message passing, spatial consistency

	\end{IEEEkeywords}

	\section{Introduction}
	\IEEEPARstart{A}{ccurate} characterization and modeling of wireless propagation channels are essential for the design, evaluation, and optimization of communication systems~\cite{wang20206g}.
	As wireless systems evolve toward broader frequency bands, larger bandwidths, and increasingly diverse application scenarios, new requirements have been imposed on channel modeling for sixth generation (6G) communication systems~\cite{cai2024toward}.
	On the one hand, the integration of communications and sensing requires channel data to be physical-environment embedded and spatially consistent~\cite{zemen2024site}.
	Specifically, channel models should capture the intrinsic mapping between the physical environment and channel characteristics, such that channel responses evolve continuously with user movement and remain physically consistent with the underlying propagation environment.
	This property is essential for supporting the development of technologies, such as beam management, target detection, and wireless simultaneous localization and mapping (SLAM)~\cite{xu2025distributedmimo, xu2025cooperative, li2024belief}.
	On the other hand, the integration of communications and artificial intelligence (AI) requires massive and high-quality channel data to support AI-native communication systems~\cite{cheng2025foundation}. Since AI models are data-driven, the scale, diversity, and fidelity of channel data directly determine the performance upper bounds of AI-native systems.

	Conventional channel modeling approaches can be broadly categorized into deterministic channel modeling and stochastic channel modeling.
	Deterministic channel modeling explicitly constructs the geometric structure and electromagnetic properties of the propagation environment, and employs computational electromagnetic techniques, such as ray tracing~\cite{kanhere2023calibration, yuan2024efficient}, to simulate the propagation process.
	Although deterministic methods establish a direct mapping from the physical propagation environment to channel responses, they are usually computationally expensive, and inaccurate electromagnetic assumptions can lead to unrealistic channel parameters.
	Stochastic channel models can be further divided into non-geometry-based stochastic models (NGSMs) and geometry-based stochastic models (GBSMs). NGSMs characterize channel parameters through statistical distributions, without explicitly considering the geometric structure of the propagation environment.
	By contrast, GBSMs introduce geometric information through randomly distributed scatterers or clusters that do not necessarily map to the real propagation environment~\cite{yang2019cluster, huang2023mixed}.
	Although GBSMs are computationally efficient and have been widely adopted by 3GPP~\cite{3gpp38901}, ITU-R~\cite{itu2017imt2020eval}, and IEEE 802.11~\cite{maltsev2016channel}, their geometric interpretability remains limited due to weak environment embedding.

	Recently, AI has emerged as a powerful tool for channel parameter generation. Existing AI-driven methods can be broadly categorized into radio frequency (RF)-data-driven channel generation and multi-modal environment-to-channel mapping generation.
	For RF-data-driven methods, generative AI models are employed to augment limited RF channel data, including channel distribution learning for synthetic data generation~\cite{xiao2022channelgan, sengupta2023generative}, channel extrapolation toward larger bandwidths or higher resolutions~\cite{balevi2021high, balevi2021wideband}, and channel generation at unobserved locations based on measurements at observed locations~\cite{xia2022generative, lee2026generating}.
	However, these methods lack explicit physical-environment embedding, which limits their environmental generalization capability and spatial consistency.
	For multi-modal environment-to-channel mapping methods, existing studies mainly focus on large-scale channel fading characteristics. A number of studies have investigated radio map generation, which describes the spatial distribution of path loss or received signal power, using diffusion models~\cite{wang2024radiodiff, luo2024rm, jia2025rmdm}, generative adversarial networks (GANs)~\cite{vankayala2021radio}, and graph neural networks (GNNs)~\cite{li2024radiogat, bufort2025data}.
	Most of these methods adopt two-dimensional (2D) bird's-eye-view maps as global environmental inputs, while more detailed multi-modal environmental priors, such as RGB images, depth images, and point clouds, have also been introduced for prediction~\cite{wei2024intelligent, sun2024multi}.
	Nevertheless, the most essential channel characteristics, i.e., the fine-grained small-scale fading behavior, are determined by the channel parameters of multipath components.
	However, environment-aware channel multipath parameter generation is still in its infancy.
	The authors in~\cite{wang2024graph} introduced GNN into the propagation graph~\cite{tian2016semi} constructed on ray-tracing-derived paths to generate small-scale characteristics. The authors in~\cite{han2026synesthesia} made preliminary explorations into the identification of multipath scatterers based on LiDAR in dynamic vehicular networks.
	In addition, recent studies have explored direct
	environment-to-multipath parameter generation.
	Inspired by synesthesia of human, synesthesia of machines (SoM)~\cite{cheng2024intelligent} was
	proposed to enable the cross-modal channel data generation
	based on multimodal sensing data, such as RGB images, depth images, and LiDAR point clouds~\cite{huang2025llm4mg, han2025wico}. However, these studies mainly use co-sourced sensing data, which are collected by sensors co-located with the receiver (Rx) and mainly capture the locally visible environment from the Rx viewpoint. Therefore, they mainly focus on line-of-sight (LoS) scenarios and their applicability to non-line-of-sight (NLoS) remains limited.

	While the above studies have made important contributions to channel characterization towards 6G, there are still critical limitations.
	\textit{i)}
	Deterministic channel modeling methods are computationally expensive, and their accuracy can be limited by simplified modeling assumptions and uncertainties in electromagnetic parameters.
	\textit{ii)} Stochastic channel modeling methods are generally computationally efficient, but their non-explicit or weak mapping to the real physical propagation environment limits geometric interpretability and spatial consistency, thereby hindering their use in practical environment-aware communication, sensing, and localization for 6G.
	\textit{iii)} AI-based methods have shown initial potential in RF-data-driven channel generation and environment-to-channel mapping, but current studies mainly focus on learning channel data distributions or generating large-scale fading characteristics, leaving explicit physical-environment-embedded channel multipath parameter generation insufficiently explored.
	\textit{iv)}
		Acquiring large-scale measurement channel data across diverse propagation environments is challenging and resource-intensive. Consequently, most existing studies on environment-aware channel generation rely on simulated data for training and evaluation.
		However, simulation-to-real (Sim2Real) domain gap is inevitable because of inaccurate electromagnetic assumptions, simplified geometries, etc., limiting the direct applicability of models trained on simulations to real-world environments.
		Besides measurement scarcity, practical deployment requires reducing the data acquisition overhead associated with adaptation to real-world environment. Efficient training strategy with limited measurement data therefore remains a key challenge.

		To fill the current gaps, this paper introduces WiPEM, a physical-environment-embedded learning model for spatially consistent channel multipath generation.
		The main contributions and novelties of this work are summarized as follows.
	\begin{itemize}
		\item Since channel multipath components are highly sensitive to geometric structures and propagation mechanisms, accurate generation requires physically consistent environmental feature extraction tailored to multipath propagation. To address the challenge of multipath-relevant environmental feature extraction, we develop a graph-based physical-environment embedding module for channel multipath generation.
		Specifically, the map is structured as a graph, where each node represents a sampled local surface element of the environment, and each edge encodes the potential propagation interaction between two environmental elements. Built upon this representation, a GNN with a dedicated direction-aware message-passing mechanism is developed to extract multipath-propagation-relevant environmental features under geometric constraints.

		\item To handle the variable-cardinality and unordered nature of multipath components, we formulate channel multipath generation as a set prediction problem. A detection transformer~\cite{carion2020end} (DETR)-style multipath decoding module is developed to decode unordered and variable-sized multipath parameter sets, including powers, delays, and angles of multipath components. This design enables flexible multipath generation without relying on a fixed number or predefined ordering of paths.

		\item
			To address measurement scarcity and reduce the data acquisition overhead for adaptation to real-world environments, we adopt a simulation-pretraining and measurement-data fine-tuning strategy. Pretraining on simulated data from diverse environments enables WiPEM to learn transferable multipath propagation constraints, while fine-tuning with a small amount of measurement data addresses the Sim2Real domain gap. Results show that fine-tuning on the first 30\% of the measurement data approaches the performance of training from scratch with full data, achieving cosine similarities of power delay profiles (PDPs) and power angular spectra (PAS) as 0.971 and 0.857, respectively. These results demonstrate the effectiveness of WiPEM and its training strategy in generating spatially consistent channel multipath parameters in real-world environments with reduced measurement requirements.

	\end{itemize}

	The remainder of this paper is organized as follows. Section~\ref{lab:model} introduces the network architecture of WiPEM. Section~\ref{lab:dataset} introduces the construction of the simulated dataset for pretraining and the measurement dataset for Sim2Real transfer validation. Section~\ref{lab:experiment} presents the performance evaluation results. Finally, Section~\ref{lab:conclusion} concludes the paper.

	\section{The Proposed Learning Model for Multipath Generation} \label{lab:model}

	In this section, we present the proposed wireless multipath generation network.
	We first introduce the graph-based representation of the physical propagation environment, then describe the GNN-based environmental feature extraction module, and present the DETR-style multipath decoding module.
	Finally, the overall multipath generation network and the simulation-pretraining and measurement-data fine-tuning strategy are summarized.

	\subsection{Graph-Based Environment Representation} \label{lab:graph_convert}

	\begin{figure}[!t]
		\centering
		\subfloat[]{%
			\includegraphics[width=0.48\linewidth]{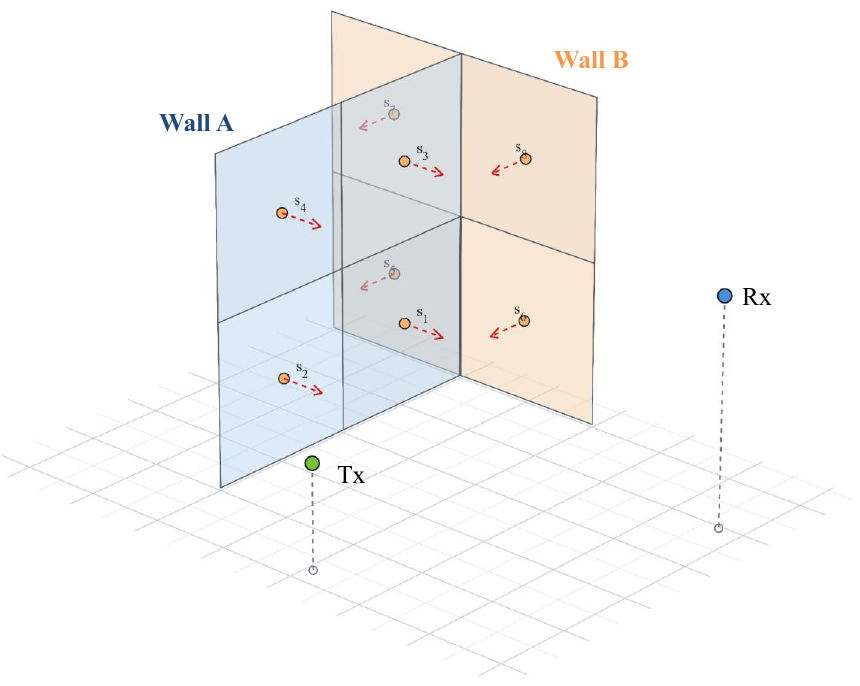}
			\label{fig:graph_tile_partition}
		}%
		\hspace{-0.05\linewidth}%
		\subfloat[]{%
			\includegraphics[width=0.48\linewidth]{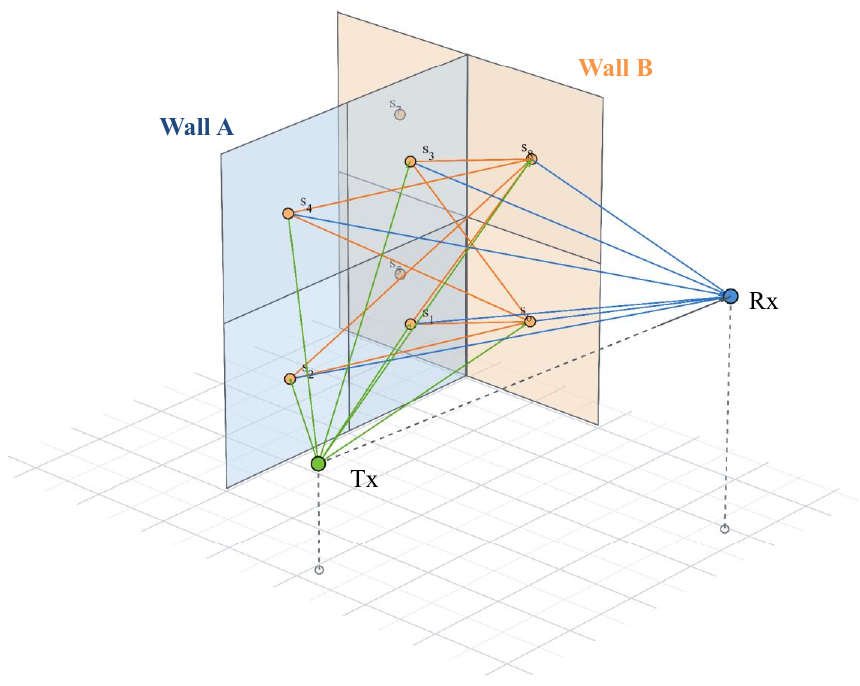}
			\label{fig:graph_visibility_edges}
		}\par
		\subfloat[]{%
			\includegraphics[width=0.8\linewidth]{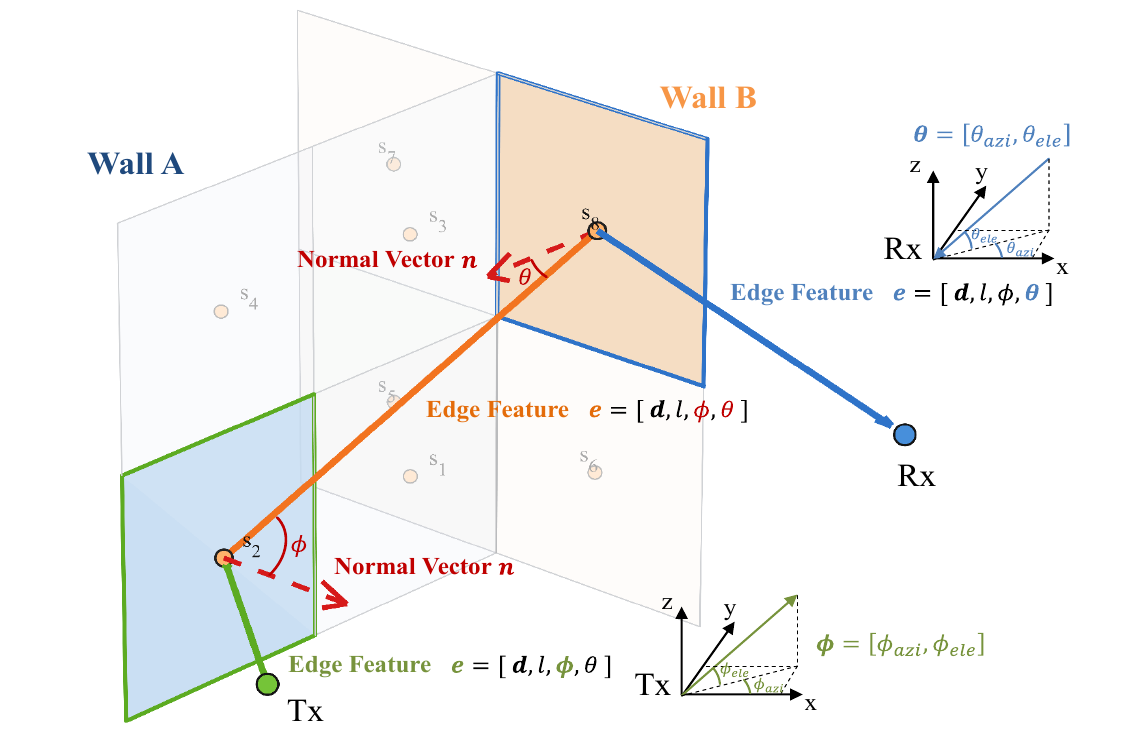}
			\label{fig:graph_edge_features}
		}
		\caption{Graph-based environment representation in a simplified two-wall scene.  For clarity, each wall is partitioned into four square surface tiles. (a) Partition of the scene surfaces into square tiles, whose centers define the scene nodes. (b) Construction of graph edges according to inter-node visibility. (c) Definition of edge-level geometric attributes for edges.}
		\label{fig:simplified_graph_representation}
	\end{figure}

	We represent the physical environment as a visibility graph for characterizing potential multipath propagation interactions.
	Without losing the essence, Fig.~\ref{fig:simplified_graph_representation} illustrates the procedure using a simplified scene composed of two perpendicular walls, a transmitter (Tx), and a receiver (Rx).
	Specifically, the surfaces in the 3D scene, such as building facades, walls, and the ground, are partitioned into finite square surface tiles, as illustrated in Fig.~\ref{fig:simplified_graph_representation}(a).
	Each tile is regarded as a potential interaction element during multipath propagation, and its geometric center is treated as a scene node in the graph.
	In addition, the Tx and Rx are also incorporated as graph nodes, serving as the starting and terminal nodes for message passing, respectively.
	Edges in the graph are then established according to the visibility relationships between nodes, as illustrated in Fig.~\ref{fig:simplified_graph_representation}(b).
	Specifically, two nodes are considered visible if the straight line connecting them is not blocked by any scene surface.
	For two visible scene nodes $u,v \in \mathcal{V}_{s}$, we add both directed edges $(u,v)$ and $(v,u)$.
	For the Tx, only outgoing edges from the Tx to visible scene nodes and to the Rx are added.
	For the Rx, only incoming edges from visible scene nodes and the Tx are retained.

\begin{figure}[!t]
		\centering
		\centering
		\includegraphics[width=\linewidth]{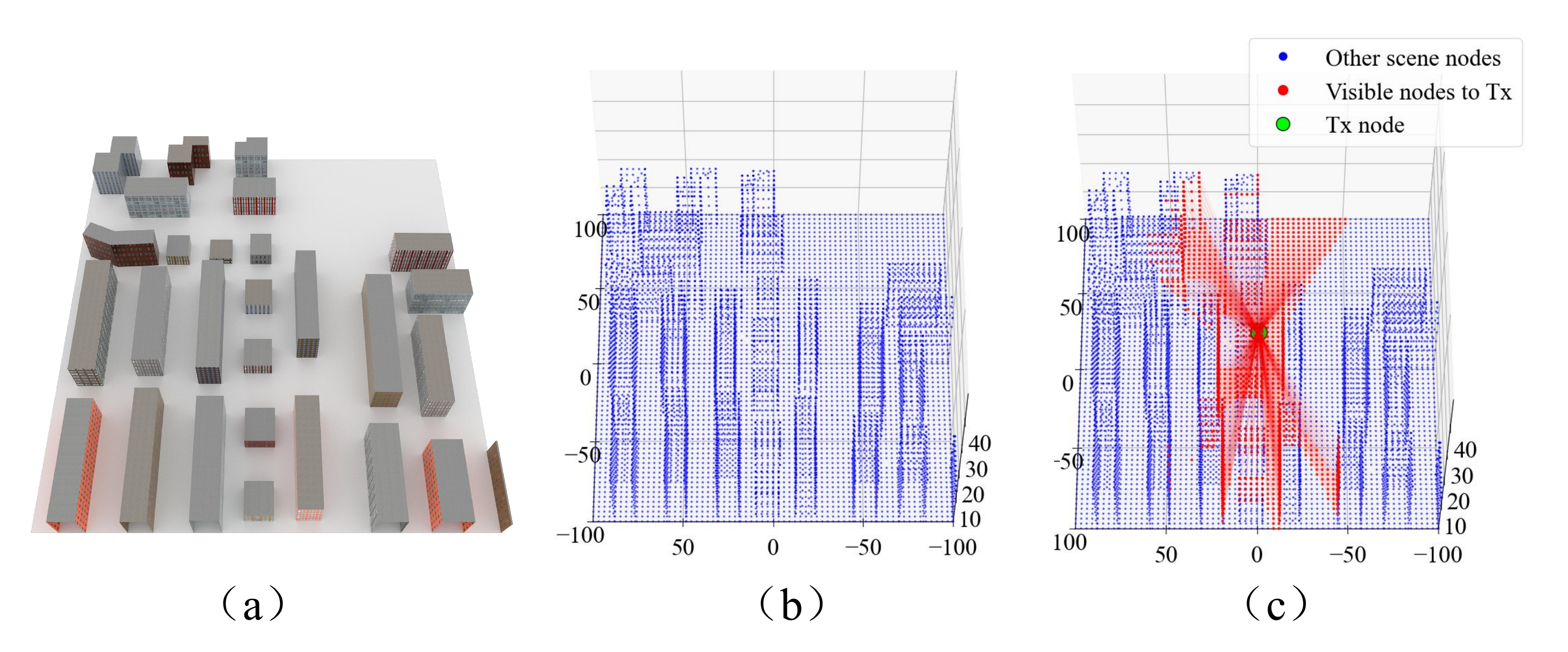}
		\caption{Visualization of graph-based modeling procedure. (a) 3D scene. (b) Visualization of sampled scene nodes with an interval of 3\,m. (c) Visualization of scene nodes visible from the Tx node.}
		\label{fig:graph_convert}
	\end{figure}

	After the graph is constructed, the raw geometric information associated with each directed edge is preserved as edge-level attributes, as shown in Fig.~\ref{fig:simplified_graph_representation}(c).
	For a directed edge from source node $j$ to target node $i$, these attributes include the edge length $l_{ij}$, the departure angular attribute $\boldsymbol{\phi}_{ij}$ at the source node, the incident angular attribute $\boldsymbol{\theta}_{ij}$ at the target node, and the 3D propagation direction vector $\mathbf{d}_{ij}$.
	The angular attributes are defined according to the endpoint types of the directed edge.
	For an edge originating from the Tx or terminating at the Rx, the corresponding angular attribute is represented as a two-dimensional global angle vector, containing the azimuth and elevation components in the global coordinate system.
	Specifically, $\boldsymbol{\phi}_{ij}$ denotes the global departure angle vector when the source node $j$ is the Tx, while $\boldsymbol{\theta}_{ij}$ denotes the global arrival angle vector when the target node $i$ is the Rx.
	For an endpoint corresponding to a scene node, the angular attribute is defined as a scalar angle between the propagation direction and the local surface normal of the associated surface tile.
	Therefore, Tx/Rx-related angular attributes preserve global directional information, whereas scene-node angular attributes encode local normal-dependent propagation geometry.
	These edge-level geometric attributes remain fixed during message passing and serve as inputs to the GNN.
	Fig.~\ref{fig:graph_convert} further demonstrates the graph-representation procedure in a complicated urban scene from the dataset in Section~\ref{lab:dataset}.
	In Fig.~\ref{fig:graph_convert}(c), only the nodes visible to the Tx and the corresponding edges are marked for clarity.

	\begin{figure}[!ht]
		\centering
		\includegraphics[width=\linewidth]{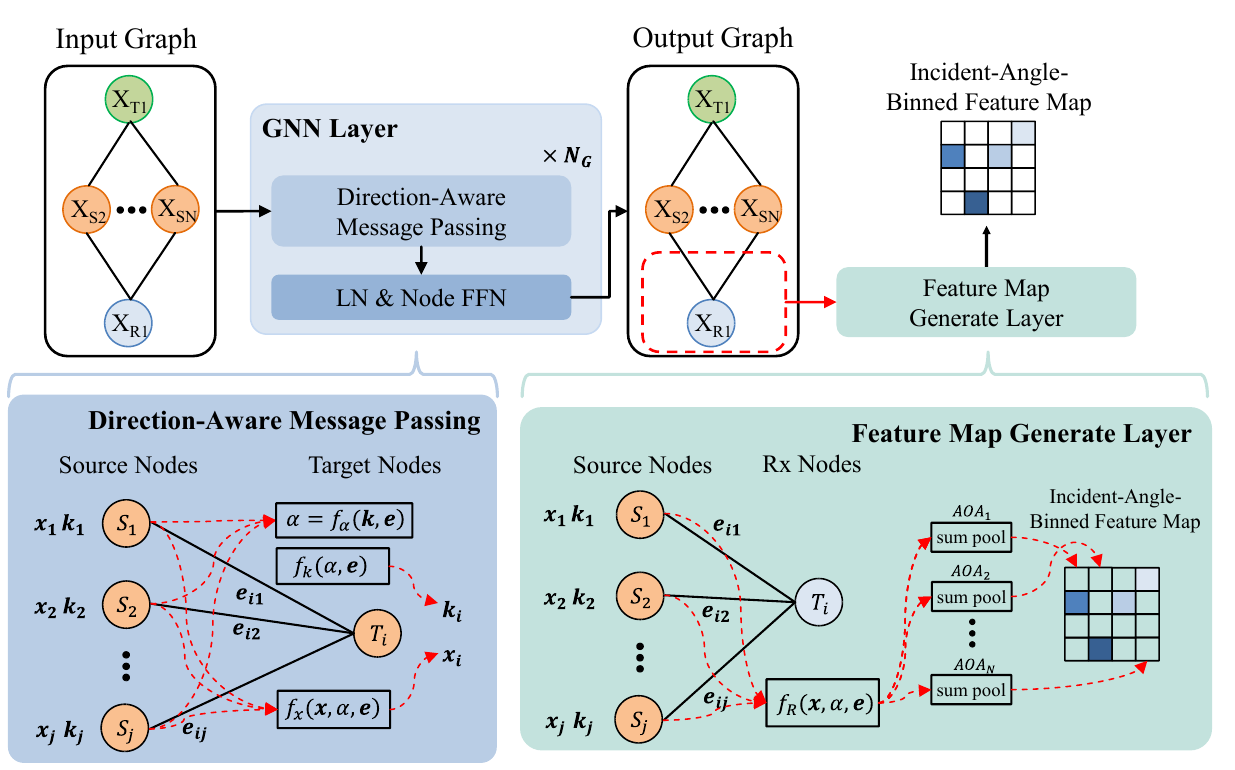}
		\caption{Processing pipeline of GNN-based multipath propagation environment feature extraction.}
		\label{fig:gnn_overview}
	\end{figure}

	\subsection{GNN-Based Environmental Feature Extraction}

	The GNN-based feature extraction module aims to extract multipath-propagation-relevant features from the graph-based environment representation.
	As illustrated in Fig.~\ref{fig:gnn_overview}, the module progressively injects propagation information from the Tx node, evaluates the direction-dependent radiation capability associated with each incoming edge, updates node-wise radiation capability and latent propagation features through graph message passing, and finally reads out an incident-angle-binned feature map at the Rx.

	\subsubsection{Node Feature Definition}

	Inspired by prior works that employ spherical harmonics (SH) as a compact representation for spherical functions, which have been widely used to model surface reflectance and directional appearance in neural rendering methods such as NeRF~\cite{yu2021plenoctrees} and Gaussian Splatting~\cite{kerbl20233d}, we introduce SH coefficients to encode directional information in the proposed GNN.
	SH provides a set of orthogonal basis functions defined on the unit sphere, which can represent a direction-dependent spherical function as a weighted combination of basis functions with different degrees and orders.
	Therefore, for a spherical function $f(\mathbf{d})$ defined over the unit direction $\mathbf{d} \in \mathbb{S}^{2}$, the forward SH transform maps the function into a set of SH coefficients:
	\begin{equation}
		k_{\ell}^{m}
		= \mathcal{S}\{f(\mathbf{d})\}
		=
		\int_{\mathbb{S}^{2}}
		f(\mathbf{d})Y_{\ell}^{m}(\mathbf{d})\,d\Omega ,
		\label{eq:sh_forward}
	\end{equation}
	where $\mathcal{S}$ denotes the SH transform, $Y_{\ell}^{m}(\mathbf{d})$ denotes the real SH basis function of degree $\ell$ and order $m$, and $k_{\ell}^{m}$ is the corresponding SH coefficient.

	In practical implementation, the SH expansion is truncated to a maximum order $L$, resulting in a finite-dimensional representation. Since each order $\ell$ contains $2\ell+1$ coefficients, the total number of SH coefficients up to order $L$ is $\sum_{\ell=0}^{L}(2\ell+1)=(L+1)^2$.
	Based on this truncated SH representation, each node $i$ is associated with an SH coefficient vector $\mathbf{k}_i \in \mathbb{R}^{(L+1)^2}$, which represents its direction-dependent radiation capability in a compact coefficient domain.
	In addition to $\mathbf{k}_i$, each node is assigned a latent feature vector $\mathbf{x}_i$, which encodes general multipath propagation information in a hidden feature space.
	Before message passing, only the Tx node is assigned a nonzero initial state, while all sampled scene nodes and the Rx node are initialized as zero vectors.
	For the Tx node, the initial SH coefficient vector is obtained from the SH transform of an omnidirectional radiation pattern, i.e., $f_{\mathrm{Tx}}(\mathbf{d}) = 1$ for all $\mathbf{d} \in \mathbb{S}^{2}$, and $\mathbf{k}_{\mathrm{Tx}}^{(0)} = \mathcal{S}\{f_{\mathrm{Tx}}(\mathbf{d})\}$. This initialization indicates that the Tx has an isotropic radiation response without directional preference.
	The latent feature vector of the Tx node is initialized as an all-one vector, i.e., $\mathbf{x}_{\mathrm{Tx}}^{(0)} = \mathbf{1}$. This provides an initial latent excitation from the Tx, allowing propagation-related information to be transferred and modulated through the geometry-conditioned edges.
	This initialization injects propagation-related information from the Tx and allows it to be progressively propagated through the visibility graph.

	\subsubsection{Incoming-Edge Radiation Capability Computation}

	\begin{figure}[!t]
		\centering
		\includegraphics[width=0.9\linewidth]{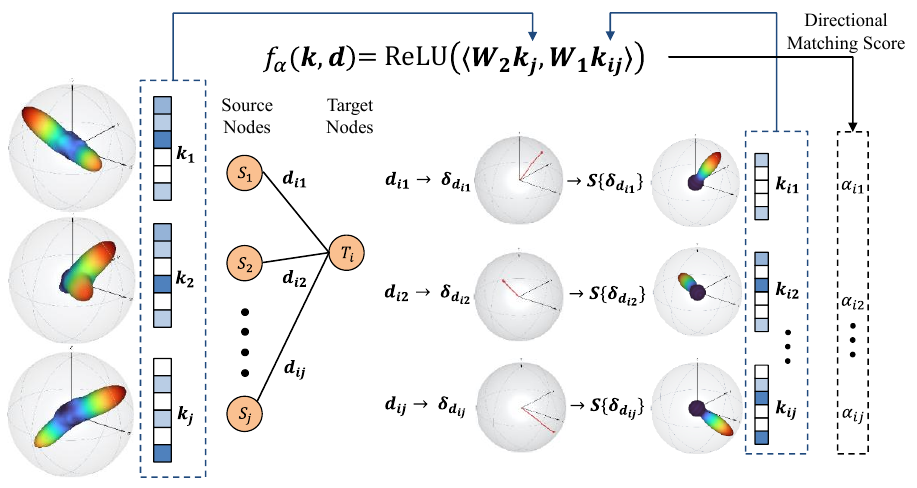}
		\caption{Computation of the direction matching score for incoming edges.}
		\label{fig:gnn-alpha}
	\end{figure}

	Given the node-wise SH representation, the radiation capabilities of a target node along its incoming edges can be computed.
	As illustrated in Fig.~\ref{fig:gnn-alpha}, for a directed edge from source node $j$ to target node $i$, the propagation direction $\mathbf{d}_{ij}$ is first transformed into an SH coefficient vector $\mathbf{k}_{ij} = \mathcal{S}\{\delta_{\mathbf{d}_{ij}}\}$, where $\delta_{\mathbf{d}_{ij}}$ denotes a directional impulse located at direction $\mathbf{d}_{ij}$.
	Based on this SH representation, the directional matching score from node $j$ to node $i$ at the $t$-th GNN layer is computed as
	\begin{equation}
		\alpha_{ij}^{(t)}
		=
		f_{\alpha}^{(t)}(\cdot)
		\triangleq
		\mathrm{ReLU}
		\left(
		\left\langle
		\mathbf{W}_{1}^{(t)}\mathbf{k}_{ij},
		\mathbf{W}_{2}^{(t)}\mathbf{k}_{j}^{(t-1)}
		\right\rangle
		\right),
		\label{eq:alpha}
	\end{equation}
	where $\mathbf{k}_{j}^{(t-1)}$ denotes the SH coefficient vector of node $j$ after the $(t-1)$-th GNN layer, $\mathbf{W}_{1}^{(t)}$ and $\mathbf{W}_{2}^{(t)}$ are the learnable projection matrices of the $t$-th layer and $\left\langle \cdot \right\rangle$ denotes the inner product.
	The score $\alpha_{ij}^{(t)}$ measures the compatibility between the propagation direction $\mathbf{d}_{ij}$ and the outgoing directional response of source node $j$.
	Specifically, $\mathbf{k}_{ij}$ can be regarded as a directional query in the SH coefficient domain, which encodes the propagation direction from node $j$ to node $i$, while $\mathbf{k}_{j}^{(t-1)}$ represents the outgoing angular response of node $j$ from the previous layer.
	The projected inner product $\left\langle
	\mathbf{W}_{1}^{(t)}\mathbf{k}_{ij},
	\mathbf{W}_{2}^{(t)}\mathbf{k}_{j}^{(t-1)}
	\right\rangle$ in~\eqref{eq:alpha} therefore provides an attention-style directional matching mechanism for evaluating the response strength of node $j$ along the target direction $\mathbf{d}_{ij}$.
	The ReLU operation enforces a non-negative response score, serving as a weighting factor in the subsequent directional aggregation.
	Moreover, the learnable projection matrices $\mathbf{W}_{1}^{(t)}$ and $\mathbf{W}_{2}^{(t)}$ extend the fixed SH-domain inner product to a layer-specific learnable similarity metric.
	The resulting score $\alpha_{ij}^{(t)}$ is then used to guide the updates of both SH coefficients and latent node features.

	\subsubsection{Node Radiation Capability Update}

\begin{figure}[!t]
		\centering
		\includegraphics[width=0.9\linewidth]{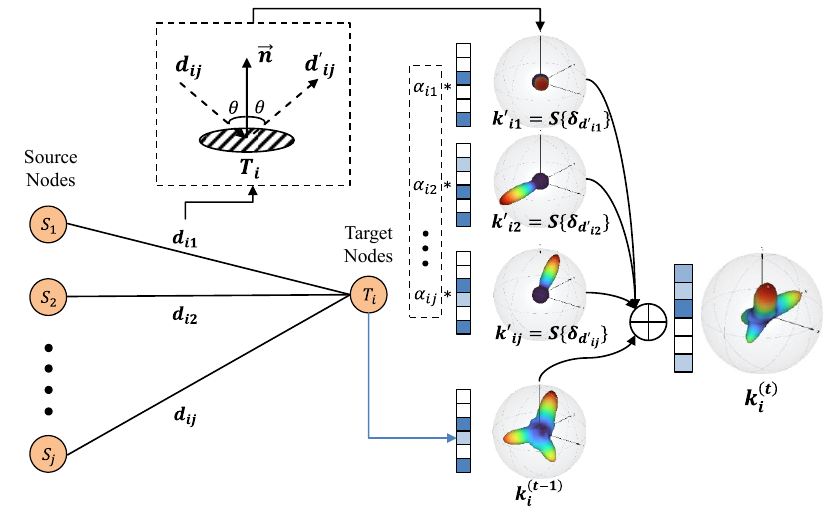}
		\caption{Update of the node radiation capability represented by the SH coefficient vector $\mathbf{k}$.}
		\label{fig:gnn-k}
	\end{figure}

	For a target scene node $i$, its SH coefficient vector is updated as
	\begin{equation}
		\mathbf{k}_{i}^{(t)}
		=
		f_{k}^{(t)}(\cdot)
		\triangleq
		\mathbf{k}_{i}^{(t-1)}
		+
		\sum_{j \in \mathcal{N}_{i}}
		\alpha_{ij}^{(t)}
		\mathcal{S}\{\delta_{\mathbf{d}'_{ij}}\},
		\label{eq:k_update}
	\end{equation}
	which is illustrated in Fig.~\ref{fig:gnn-k}, where $\mathcal{N}_{i}$ denotes the set of incoming neighboring nodes of node $i$, and $\mathbf{d}'_{ij}$ represents the ideal specular reflection direction of the incident direction $\mathbf{d}_{ij}$ at node $i$.
	Specifically, $\mathcal{S}\{\delta_{\mathbf{d}'_{ij}}\}$ encodes the reflected outgoing directional component induced by the incoming edge from $j$ to $i$, and $\alpha_{ij}^{(t)}$ determines its contribution strength.
	Therefore, the updated SH coefficient vector $\mathbf{k}_{i}^{(t)}$ aggregates the reflected directional components from incoming edges and represents the outgoing directional response of node $i$ after the current layer.
	In the next GNN layer, node $i$ can further serve as a source node for its visible outgoing edges, where $\mathbf{k}_{i}^{(t)}$ is used to compute the directional response scores for the next-hop propagation.
	As a result, the iterative SH update enables stacked GNN layers to approximate multi-hop reflection paths in the environment.

	\subsubsection{Node Latent Feature Update}

\begin{figure}[!t]
		\centering
		\includegraphics[width=0.9\linewidth]{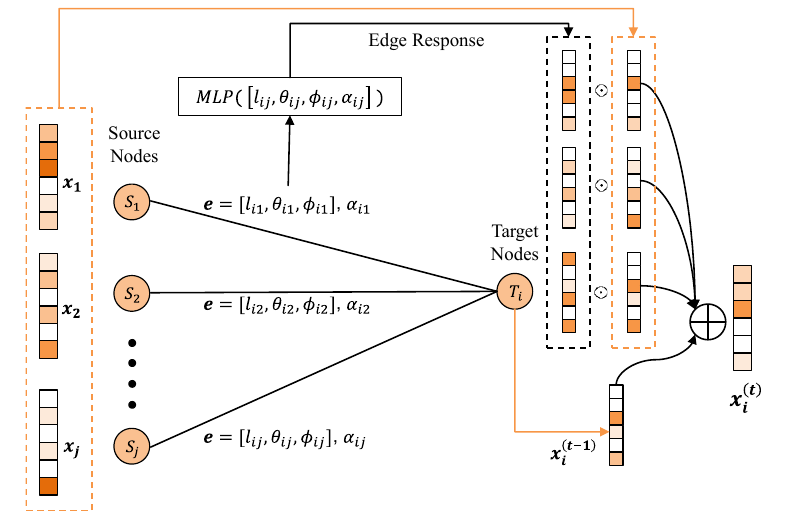}
		\caption{Latent node feature update through geometry-dependent edge response modulation.}
		\label{fig:gnn-x}
	\end{figure}

	While the SH coefficient vector describes direction-dependent radiation capability, the latent feature vector carries more general propagation information associated with each node.
	Given the direction matching score $\alpha_{ij}^{(t)}$ and the fixed geometric attributes of each edge, the latent feature of node $i$ is updated as
	\begin{equation}
		\begin{aligned}
			\mathbf{x}_{i}^{(t)}
			&=
			f_{x}^{(t)}(\cdot)
			\triangleq
			\mathbf{x}_{i}^{(t-1)} \\
			&+
			\sum_{j \in \mathcal{N}_{i}}
			\mathbf{x}_{j}^{(t-1)}
			\odot
			\mathrm{MLP}^{(t)}
			\left(
			\mathrm{cat}
			\left[
			l_{ij},
			\alpha_{ij}^{(t)},
			\boldsymbol{\theta}_{ij},
			\boldsymbol{\phi}_{ij}
			\right]
			\right),
		\end{aligned}
		\label{eq:x_update}
	\end{equation}
	which is illustrated in Fig.~\ref{fig:gnn-x}, where $\mathbf{x}_{i}^{(t-1)}$ denotes the latent feature of node $i$ after the $(t-1)$-th GNN layer, $l_{ij}$ is the edge length, $\boldsymbol{\theta}_{ij}$ is the incident angle at the target node $i$, and $\boldsymbol{\phi}_{ij}$ is the departure angle at the source node $j$. The operator $\mathrm{cat}[\cdot]$ denotes feature concatenation, and $\odot$ denotes element-wise multiplication.
	The multilayer perceptron (MLP) learns an edge response vector, which modulates the neighboring latent feature $\mathbf{x}_{j}^{(t-1)}$, so that the contribution from node $j$ to node $i$ is jointly determined by the propagation geometry and the direction-aware compatibility score.
	This design is conceptually analogous to the frequency-selective response of a physical propagation path, where propagation distance and local interactions determine path-dependent attenuation and delay-related phase variation. By applying the edge response through element-wise modulation, each directed edge acts as a learnable propagation filter in the latent space.
	Consequently, stacked message-passing layers can accumulate delay-relevant propagation signatures, which provide informative representations for the subsequent Transformer decoder to estimate multipath parameters.
	The residual term $\mathbf{x}_{i}^{(t-1)}$ preserves the previous latent state of node $i$, allowing the propagation-related node representation to be progressively updated across stacked message-passing layers.
	After message passing, the updated latent feature $\mathbf{x}_{i}^{(t)}$ is further processed by a layer normalization operation and a node-wise feed-forward network (FFN).

	Through this direction-aware message passing, the proposed GNN effectively integrates directional responses and spatial configurations to learn expressive environmental representations.

	\subsubsection{Incident-Angle-Binned Feature Map Generation}

	As illustrated in Fig.~\ref{fig:gnn_overview}, after $N_G$ GNN layers, edge responses targeting the Rx node are computed as
	\begin{equation}
		f_{R}(\cdot)
		\triangleq
		\mathbf{x}_j^{(N_G)} \odot \mathrm{MLP}\!\left(
		\mathrm{cat}\!\left[
		l_{ij},\,
		\alpha_{ij},\,
		\boldsymbol{\theta}_{ij},\,
		\boldsymbol{\phi}_{ij}
		\right]
		\right) .
	\end{equation}
	For all edges targeting the Rx node, the resulting responses are grouped according to their incident angles and discretized into elevation and azimuth bins.
	Sum-pooling is then applied within each angular bin to construct an incident-angle-binned feature map of size $N_{\mathrm{ele}} \times N_{\mathrm{azi}} \times C$,
	where $N_{\mathrm{ele}}$ and $N_{\mathrm{azi}}$ denote the numbers of elevation and azimuth bins, respectively, and $C$ represents the dimensionality of the edge responses.

	\begin{figure*}[!t]
		\centering
		\includegraphics[width=\textwidth]{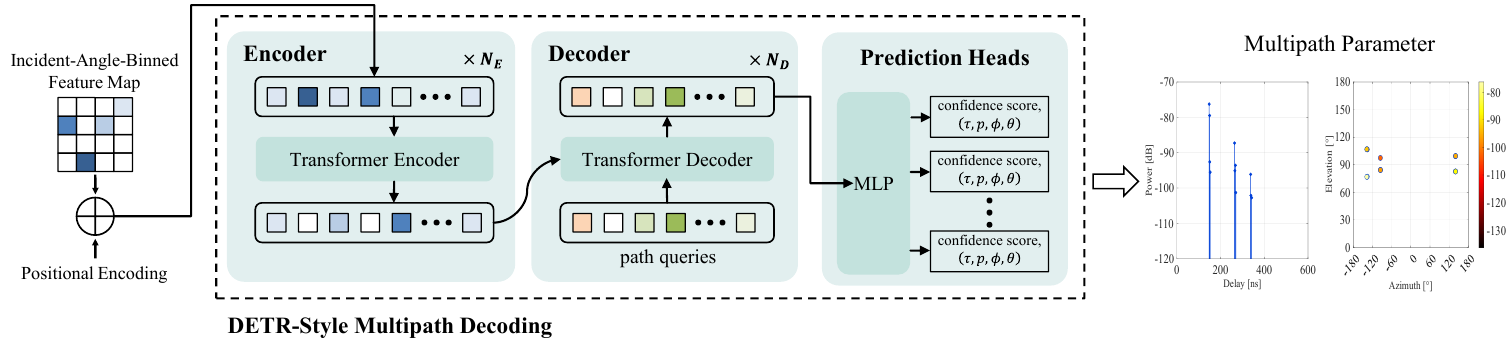}
		\caption{Architecture of the DETR-Style Multipath Decoding module.}
		\label{fig:detr}
	\end{figure*}

	\subsection{DETR-Style Multipath Decoding}

	Based on the incident-angle-binned feature map extracted by the GNN,
	the DETR-style multipath decoding module employs a Transformer encoder--decoder architecture~\cite{carion2020end} to decode multipath channel parameters, as illustrated in Fig.~\ref{fig:detr}.
	Specifically, the decoding module outputs a fixed-size set of multipath components in parallel,
	where each element corresponds to a potential multipath component characterized by its delay, power, elevation angle, azimuth angle, and the associated confidence score.

	\subsubsection{Set Prediction and Matching Loss Design}

	The multipath parameter estimation task is formulated as a set prediction problem.
	In each forward pass, the decoder outputs a fixed-size set of $N$ multipath predictions,
	where $N$ denotes the maximum number of propagation paths that the decoding module can output.
	The ground-truth set is padded with empty path labels to match the same cardinality,
	thereby enabling set-level alignment.

	Let the ground-truth multipath set be denoted as $\mathbf{y}=\{y_i\}_{i=1}^{N}$,
	and the predicted set as $\hat{\mathbf{y}}=\{\hat{y}_i\}_{i=1}^{N}$.
	Each ground-truth path is represented as $y_i = (\tau_i, p_i, \theta_i, \phi_i, c_i)$,
	where $\tau_i$, $p_i$, $\theta_i$, $\phi_i$, and $c_i$ denote the delay, power, elevation angle, azimuth angle, and path existence label, respectively.
	Specifically, $c_i \in \{0,1\}$ indicates whether the path is valid, where $c_i=0$ corresponds to padded entries and $c_i=1$ represents physically existing multipath components.
	Meanwhile, the predicted path is given by $\hat{y}_i = (\hat{\tau}_i, \hat{p}_i, \hat{\theta}_i, \hat{\phi}_i, \hat{c}_i)$,
	where $\hat{c}_i \in (0,1)$ is obtained via a sigmoid activation function and represents the predicted probability of path existence.

	To enforce one-to-one correspondence and prevent duplicate predictions,
	an optimal bipartite matching between the predicted and ground-truth sets is established using the Hungarian algorithm~\cite{kuhn1955hungarian}.
	Specifically, the optimal permutation is obtained by minimizing the matching cost
	\begin{equation}
		\hat{\sigma}
		=
		\arg\min_{\sigma\in S_N}
		\sum_{i=1}^{N}
		L_{\mathrm{match}}\big(y_i,\hat{y}_{\sigma(i)}\big),
	\end{equation}
	where $S_N$ denotes the set of all permutations of length $N$.

	The matching cost jointly considers the confidence prediction and the regression error of multipath parameters, and is defined as
	\begin{equation}
		L_{\mathrm{match}}\big(y_i,\hat{y}_{\sigma(i)}\big)
		=\mathbb{I}_i\!\left[-\log\hat{c}_{\sigma(i)}
		+L_{\mathrm{reg}}\big(y_i,\hat{y}_{\sigma(i)}\big)\right],
	\end{equation}
	where $\mathbb{I}_i\triangleq\mathbb{I}_{\{c_i\neq0\}}$ indicates a valid path, while $c_i=0$ corresponds to a padded empty path.

	The regression loss is formulated as
	\begin{equation}
		L_{\mathrm{reg}}
		=\sum_{z\in\{\tau,p,\theta,\phi\}}
		\lambda_z\big|z_i-\hat{z}_{\sigma(i)}\big|,
	\end{equation}
	where $\lambda_{\tau}$, $\lambda_{p}$, $\lambda_{\theta}$, and $\lambda_{\phi}$ are weighting coefficients.

	With $j_i=\hat{\sigma}(i)$ denoting the prediction index matched to target $i$, the Hungarian loss is
	\begin{equation}
		L_{\mathrm{Hungarian}}(\mathbf{y},\hat{\mathbf{y}})
		=\sum_{i=1}^{N}\bigl[
		\mathrm{BCE}(c_i,\hat{c}_{j_i})
		+\mathbb{I}_i L_{\mathrm{reg}}(y_i,\hat{y}_{j_i})
		\bigr].
		\label{eq:hungarian}
	\end{equation}
	The binary cross-entropy ($\mathrm{BCE}$) term supervises path existence for all queries, including those assigned to padded entries, whereas the regression term applies only to valid paths.
	Combined with one-to-one matching, this loss discourages duplicate predictions and supports unordered sets with a variable number of valid paths.

	\subsubsection{Transformer Encoder--Decoder Architecture}

	The DETR-style multipath decoding module consists of an encoder, a decoder, and an FFN. Specifically, the angular feature map extracted by the GNN is first projected into a unified embedding space through a linear transformation, and then flattened into a sequence as input to the Transformer encoder. The encoder is composed of multiple layers of self-attention and feed-forward networks to capture global correlations among different angular regions. Positional encodings are incorporated to preserve the spatial structure of the angular domain.

	In the decoding stage, $N$ learnable path queries are introduced as inputs to the Transformer decoder, where each query corresponds to a potential multipath component. Through self-attention and cross-attention, the queries interact with the global angular features and progressively aggregate path-related information.
	The output embeddings of the decoder are further fed into a shared feed-forward prediction network, which regresses the delay, power, elevation angle, azimuth angle, and confidence score for each path in parallel.

	By introducing learnable path queries, the decoder follows a slot-based set prediction paradigm. Each query gradually specializes in representing a distinct multipath component during training, guided by the attention mechanism and the Hungarian matching loss. This design effectively suppresses redundant predictions and encourages diverse and stable multipath estimation.

	\subsection{Overall Architecture and Training Strategy}

	\subsubsection{Overall Architecture}

	\begin{figure*}[!t]
		\centering
		\includegraphics[width=\textwidth]{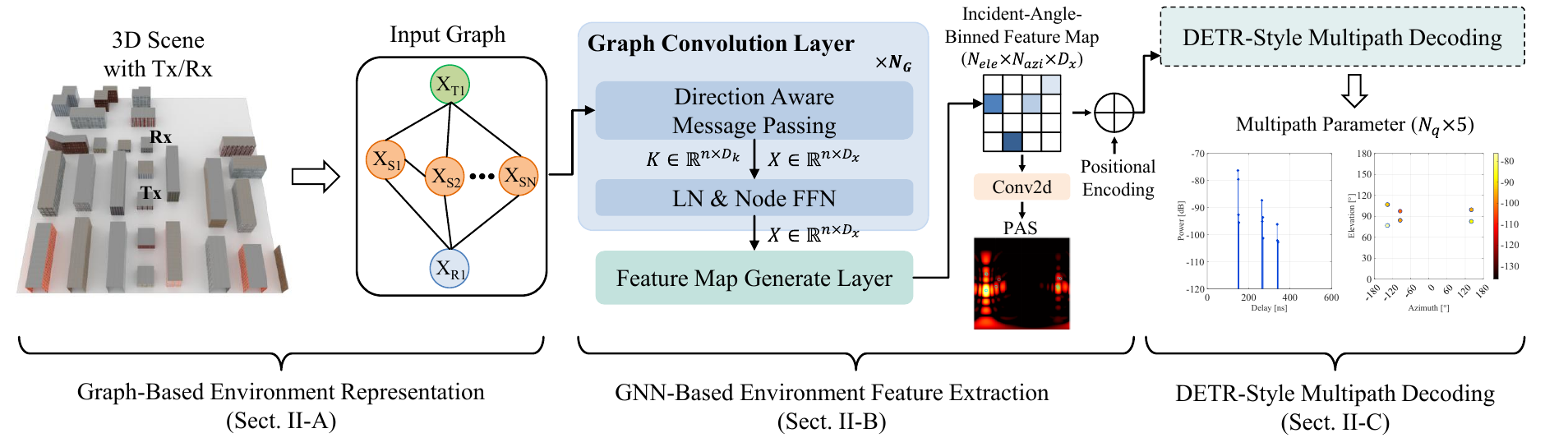}
		\caption{Overall architecture of the proposed WiPEM multipath generation network.}
		\label{fig:overview}
	\end{figure*}

	The overall architecture of the proposed network is summarized in Fig.~\ref{fig:overview}.
	The network consists of three functional modules corresponding to the preceding subsections.
	First, the global 3D propagation environment is converted into a propagation graph, where sampled environmental elements, the Tx, and the Rx are represented as graph nodes, and visible node pairs are connected by directed edges with geometric attributes.
	Second, the GNN with a direction-aware message passing mechanism propagates Tx-injected information over the graph and extracts an incident-angle-binned feature map at the Rx, thereby embedding the physical environment into an angular representation relevant to multipath propagation.
	Third, the DETR-style multipath decoding module takes the GNN-extracted feature map as input and predicts an unordered, variable-cardinality set of multipath parameters, including path delay, power, angle, and existence confidence.
	The network architecture parameters are summarized in Table~\ref{tab:network_architecture}.

	\begin{table}[!t]
		\centering
		\begingroup
		\scriptsize
		\setlength{\tabcolsep}{2.5pt}
		\renewcommand{\arraystretch}{1.06}

		\begin{threeparttable}
			\caption{Network Architecture Parameters}
			\label{tab:network_architecture}

			\begin{tabularx}{\columnwidth}{%
					@{}>{\raggedright\arraybackslash}X c@{}}
				\toprule
				Parameter & Setting \\
				\midrule

				\multicolumn{2}{@{}l@{}}{%
					\emph{Graph-Based Environment Representation}} \\
				Maximum SH order $L$
				& $15$ \\
				SH coefficient dimension $D_k=(L+1)^2$
				& $256$ \\
				Node latent feature dimension $D_x$
				& $128$ \\
				\midrule

				\multicolumn{2}{@{}l@{}}{%
					\emph{GNN-Based Environmental Feature Extraction}} \\
				Number of GNN layers $N_G$
				& $3$ \\
				Incident-angle-binned feature map at the Rx
				& $N_{\mathrm{ele}}\!\times N_{\mathrm{azi}}
				=45\!\times90$ \\
				Directional matching projections
				$\mathbf{W}_{1}^{(t)}$ and $\mathbf{W}_{2}^{(t)}$
				& $4$ heads $\times\,64$ \\
				Edge-response MLP $\mathrm{MLP}^{(t)}$
				& $6\!\rightarrow64\!\rightarrow128\!\rightarrow128$ \\
				Layer normalization and node-wise FFN
				& $\mathrm{LN}(128)$;
				$128\!\rightarrow256\!\rightarrow128$ \\
				\midrule

				\multicolumn{2}{@{}l@{}}{%
					\emph{DETR-Style Multipath Decoding}} \\
				Transformer embedding dimension $D$
				& $384$ \\
				Transformer encoder / decoder layers
				& $4/4$ \\
				Transformer multi-head attention
				& $8$ heads $\times\,48$ \\
				Transformer FFN
				& $384\!\rightarrow1024\!\rightarrow384$ \\
				Number of learnable path queries $N_q$
				& $20$ \\
				Path-existence prediction head
				& $384\!\rightarrow384\!\rightarrow1$ \\
				Multipath-parameter prediction head
				& $384\!\rightarrow384\!\rightarrow384\!\rightarrow4$ \\
				\bottomrule
			\end{tabularx}

			\begin{tablenotes}[flushleft]
				\scriptsize
				\item[]
				\textit{Note:}
				The notation
				$d_0\!\rightarrow d_1\!\rightarrow\cdots\!\rightarrow d_K$
				denotes the input, hidden, and output feature dimensions
				of a network in sequence.
			\end{tablenotes}
		\end{threeparttable}

		\endgroup
	\end{table}

	\subsubsection{Training Strategy}

		To address the measurement scarcity and reduce data acquisition overhead in real-world deployment, WiPEM is pretrained on large-scale simulated data covering diverse environments to learn physically consistent multipath propagation features. Building on this foundation, fine-tuning with measurement data enables adaptation to real-world propagation characteristics and mitigates the Sim2Real domain gap.

	The pretraining based on simulation data is conducted in two stages. First, the GNN-based environmental feature extractor is pretrained using the PAS as the supervision target. The incident-angle-binned feature map is processed by a 2D convolutional head to predict the PAS, and the MSE between the predicted and ground-truth PASs is used as the pretraining objective. This stage guides the GNN to learn the directional geometric constraints of multipath propagation. Second, the pretrained GNN is connected to the DETR-style multipath decoding module for end-to-end training on simulated data. The complete network is optimized using the Hungarian set prediction loss in~\eqref{eq:hungarian}, while a reduced learning rate is assigned to the direction-aware matching parameters defined in~\eqref{eq:alpha}, thereby preserving the learned directional propagation representation.

	For Sim2Real adaptation, WiPEM is initialized with simulation-pretrained parameters and fine-tuned end-to-end on measurement channel data. This enables joint adaptation of the physical-environment representation and the multipath set decoder to real-world propagation characteristics.

	\section{Dataset Construction}
	\label{lab:dataset}

	This section presents paired physical-environment and multipath channel datasets from simulations and measurements. The simulated dataset supports pretraining and validating its foundational capability, while the measurement dataset supports few-shot adaptation and evaluation in a real propagation environment.

	\subsection{Simulation Dataset for Pretraining}

	The simulation dataset comprises 180 urban scenes derived from OpenStreetMap~\cite{OSMPlanet2017}, each covering an area of $200\,\mathrm{m} \times 200\,\mathrm{m}$. The three-dimensional geometry of each scene is reconstructed from building footprints and floor counts, assuming a floor height of $3\,\mathrm{m}$. Within each scene, 10 Tx locations are selected, and 10 Rx locations are randomly sampled around each Tx. This deployment yields 100 Tx--Rx links per scene and 18,000 links across the dataset.

	The reconstructed geometry and the Tx--Rx coordinates serve as inputs to Sionna RT~\cite{hoydis2023sionna} for channel simulation.
	The Tx and Rx heights are $15\,\mathrm{m}$ and $1.5\,\mathrm{m}$, respectively, and the carrier frequency is $5.9\,\mathrm{GHz}$. For each link, the ray tracer considers the line-of-sight path, when present, and reflected paths with up to three reflections. Each resolved multipath component (MPC) is characterized by its propagation delay, path power, and azimuth and elevation angles of arrival.

\begin{figure*}[!t]
		\centering
		\subfloat[]{%
			\includegraphics[width=0.16\linewidth,valign=b]{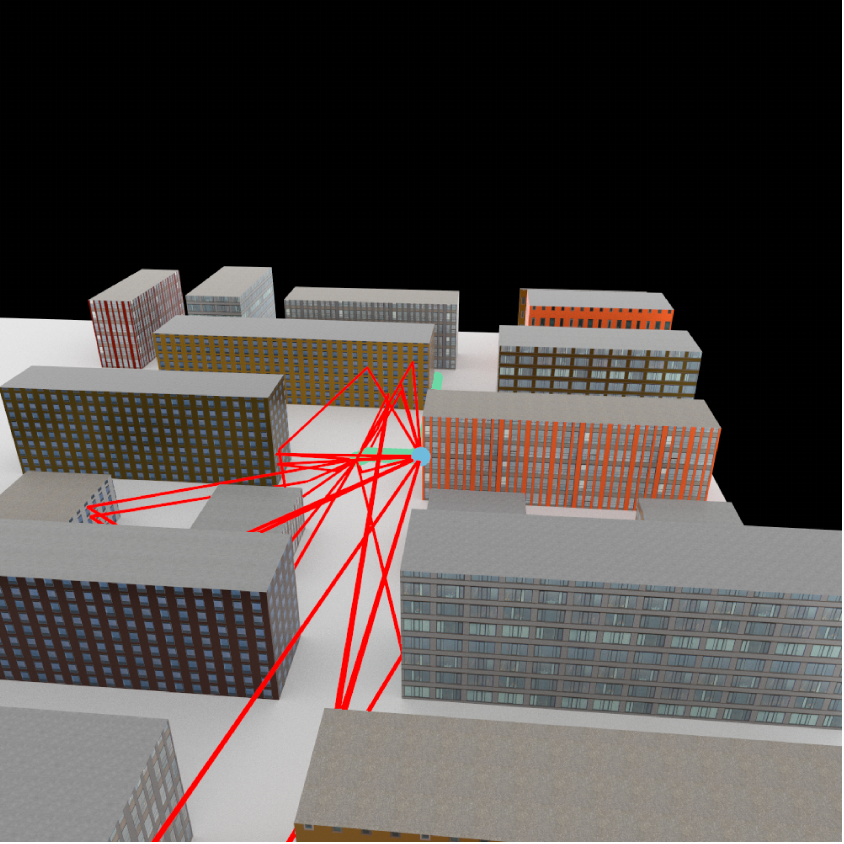}}
		\hfill
		\subfloat[]{%
			\includegraphics[width=0.20\linewidth,valign=b]{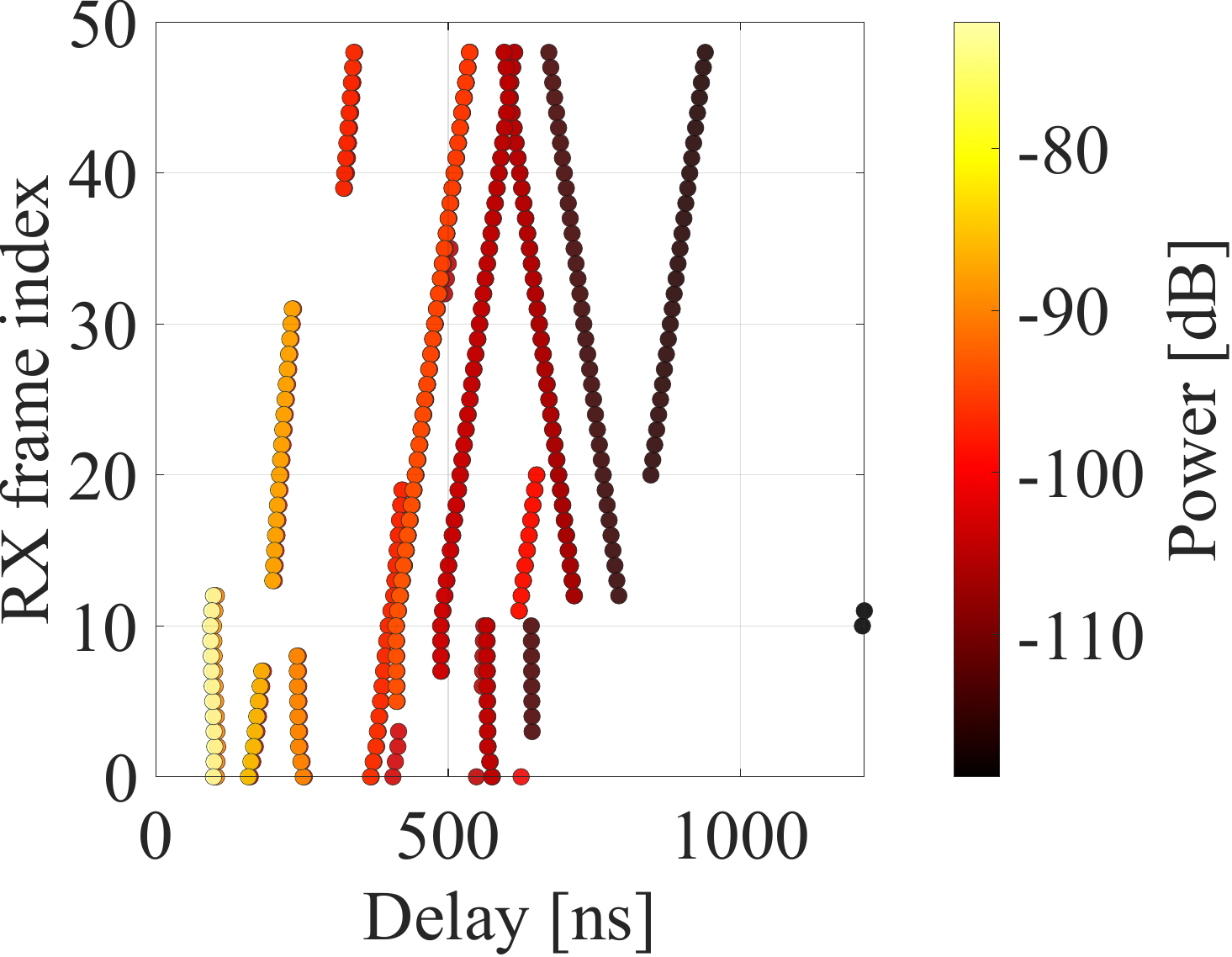}}
		\hfill
		\subfloat[]{%
			\includegraphics[width=0.20\linewidth,valign=b]{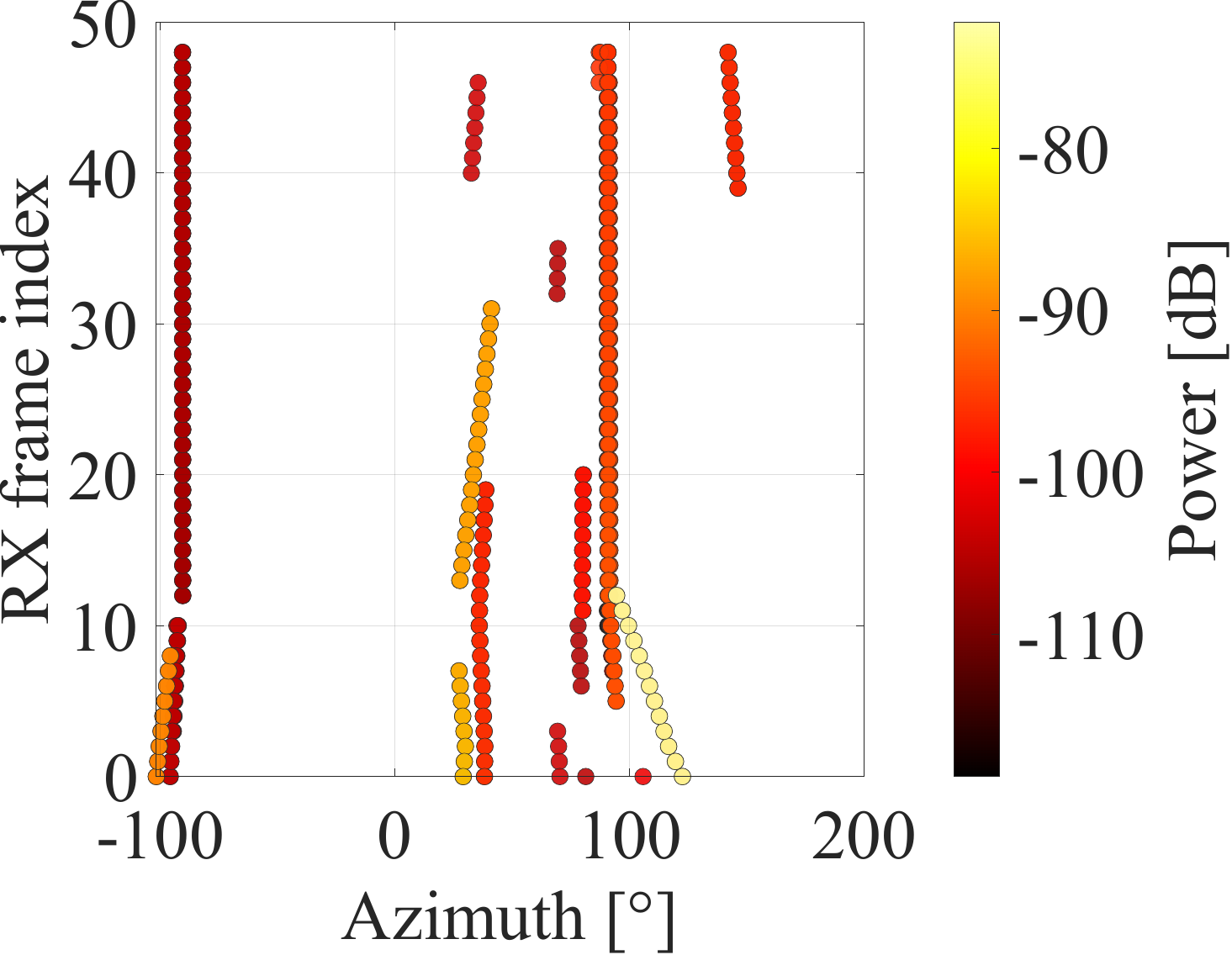}}
		\hfill
		\subfloat[]{%
			\includegraphics[width=0.20\linewidth,valign=b]{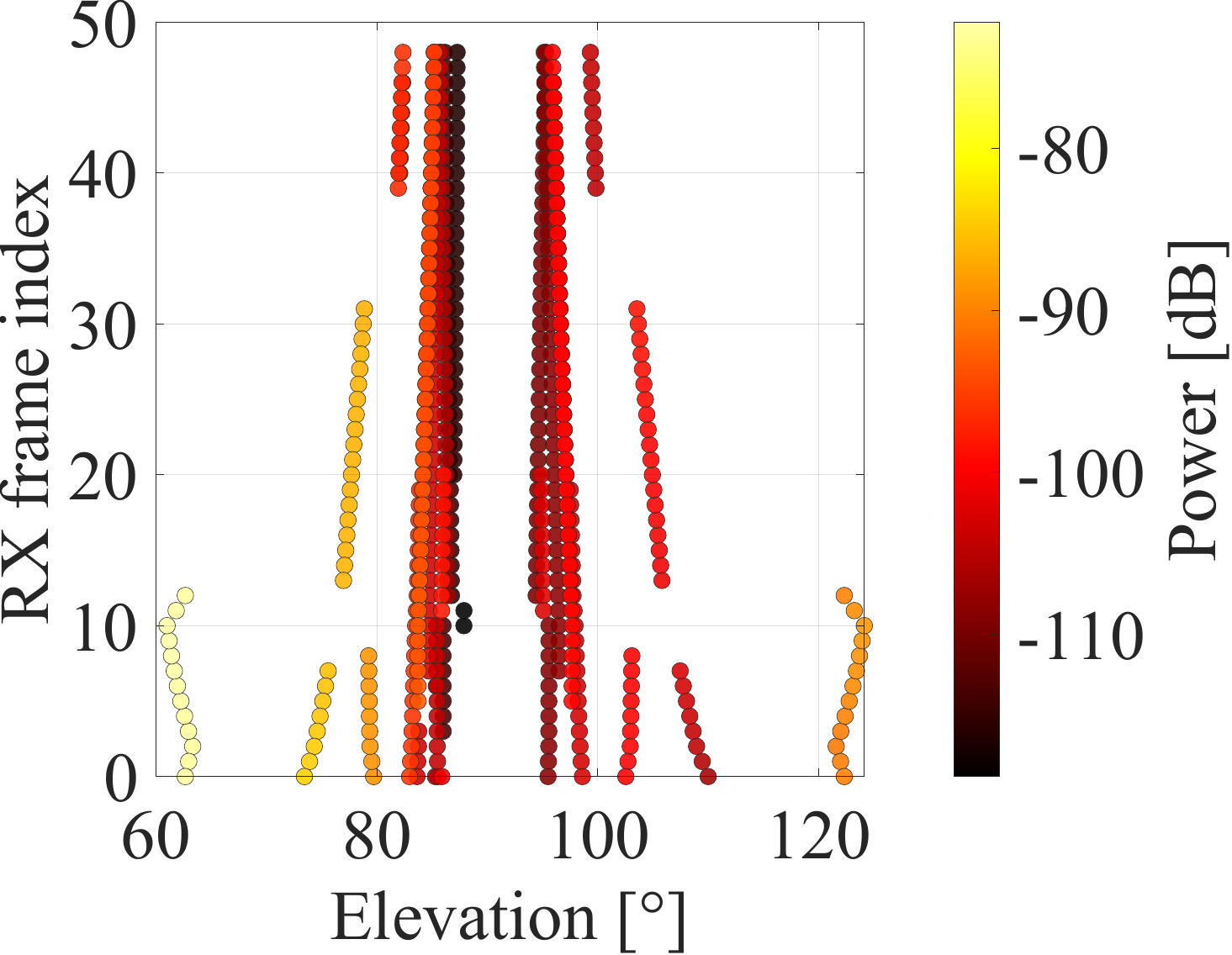}}
		\hfill
		\subfloat[]{%
			\includegraphics[width=0.15\linewidth,valign=b]{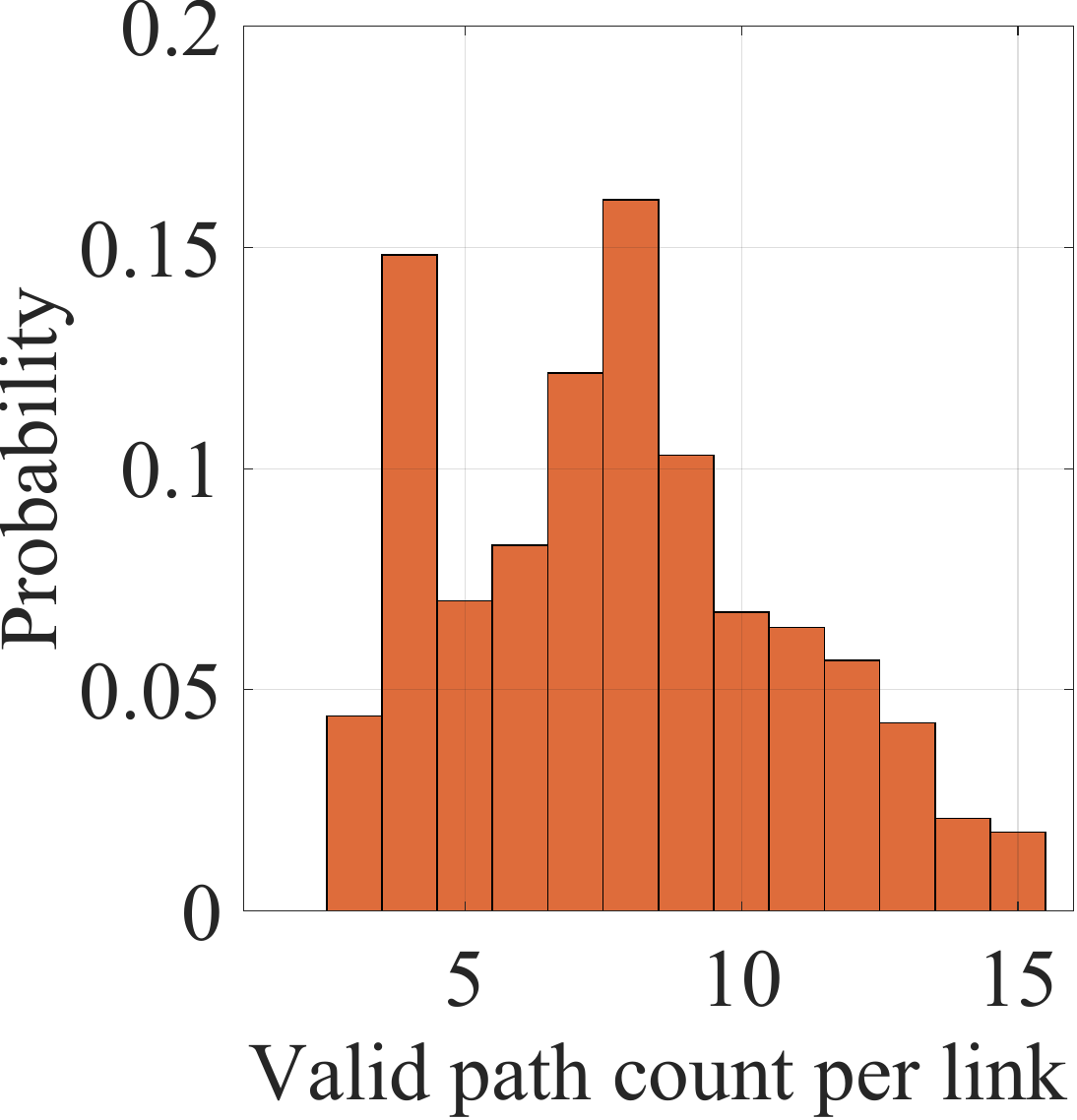}}
		\caption{Simulated multipath characteristics. (a) A representative urban scene. (b)--(d) Evolution of path delay, azimuth of arrival, and elevation of arrival, respectively, along the Rx trajectory in the selected scene. (e) Distribution of the number of valid MPCs per link across the entire simulation dataset.}
		\label{fig:scenario}
	\end{figure*}

	In addition to the individually sampled links, one continuous $50\,\mathrm{m}$ Rx trajectory is simulated in each scene to characterize the spatial evolution of the multipath parameters. Fig.~\ref{fig:scenario}(a) illustrates a representative urban scene. Fig.~\ref{fig:scenario}(b)--(d) show how the path delays and arrival angles evolve along the Rx trajectory in that scene. The distribution of the number of valid MPCs per link, aggregated over all 180 scenes, is shown in Fig.~\ref{fig:scenario}(e).
	Table~\ref{tab:dataset_statistics} summarizes the simulation dataset.

	\begin{table}[tbp]
		\centering
		\caption{Simulation Dataset Statistics}
		\label{tab:dataset_statistics}
		\begin{tabular}{lc}
			\toprule
			Parameter & Value \\
			\midrule
			Number of maps & 180 \\
			Map dimensions & $200\,\mathrm{m} \times 200\,\mathrm{m}$ \\
			Tx locations per map & 10 \\
			Sampled Rx locations per Tx & 10 \\
			Sampled links per map & 100 \\
			Total sampled links & 18,000 \\
			Rx trajectories per map & 1 \\
			Trajectory length & $50\,\mathrm{m}$ \\
			Tx / Rx height & $15\,\mathrm{m}$ / $1.5\,\mathrm{m}$ \\
			Carrier frequency & $5.9\,\mathrm{GHz}$ \\
			Maximum reflection order & 3 \\
			\bottomrule
		\end{tabular}
	\end{table}

	\subsection{Measurement Dataset for Sim2Real Adaption and Validation}
	\label{subsec:measured_dataset}

	\subsubsection{Measurement Campaign}

\begin{figure}[!t]
		\centering
		\includegraphics[width=\linewidth]{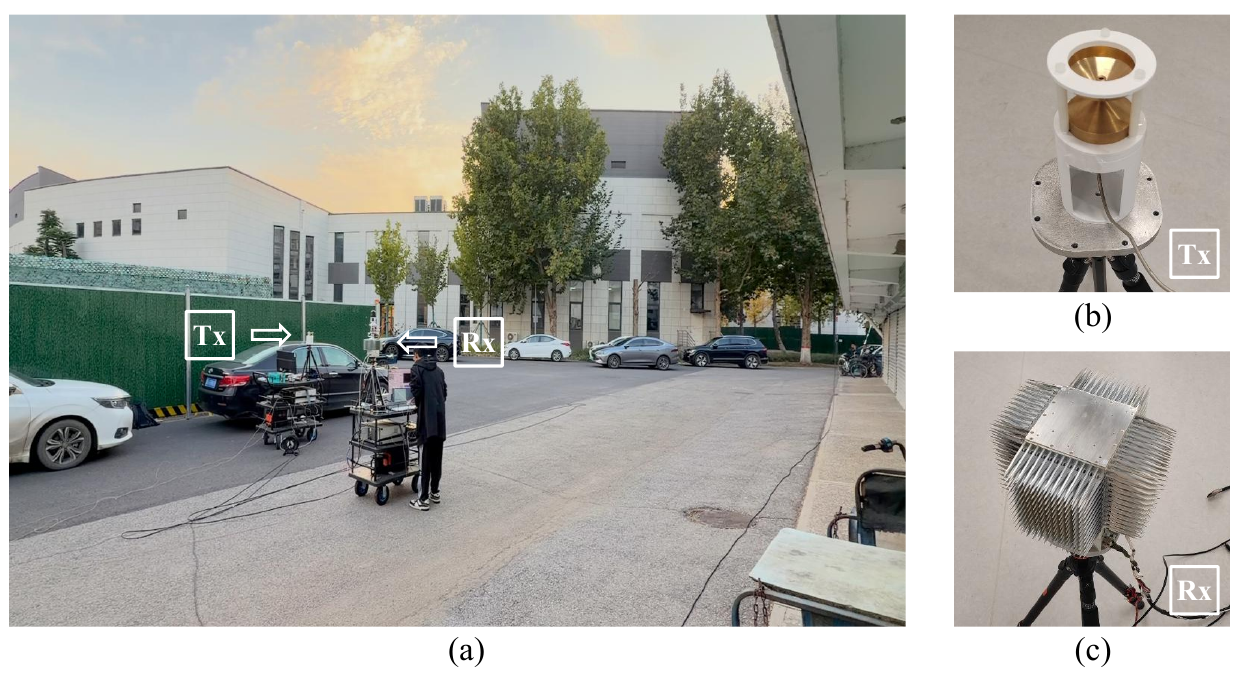}
		\caption{Channel measurement campaign. (a) A photo taken during measurement. (b) Single omnidirectional antenna. (c) Switched antenna array with 512 elements.}
		\label{fig:hareware}
	\end{figure}

		The measurement dataset was acquired along a continuous trajectory in a real-world scenario shown in Fig.~\ref{fig:hareware}(a). During the measurement, a single-antenna node shown in Fig.~\ref{fig:hareware}(b) was fixed as the Tx, while a switched antenna array, as shown in Fig.~\ref{fig:hareware}(c), with 512 dual-polarized antenna ports on four sides was moved along the trajectory as the Rx.

		The channel sounder operates at 12\,GHz with an instantaneous bandwidth of 768\,MHz and transmits length-2047 Zadoff--Chu (ZC) sequences. The sounding frame structure contains two guard sequences, one at each end, a margin sequence to accommodate propagation delays, and four core sequences for averaging. The received core sequences are averaged and correlated with the transmitted sequence to obtain the channel impulse response (CIR). Each port is allocated approximately $19.53\,\mu\mathrm{s}$, allowing a complete snapshot across all 512 receive ports to be acquired in 10\,ms and enabling dynamic channel measurements along the moving Rx trajectory.
		A LiDAR with an inertial measurement unit (IMU) operates simultaneously to provide environmental mapping, receiver localization, and array-orientation information.

	\subsubsection{Environment Reconstruction and Multipath Parameter Estimation}

\begin{figure}[!t]
		\centering
		\includegraphics[width=\linewidth]{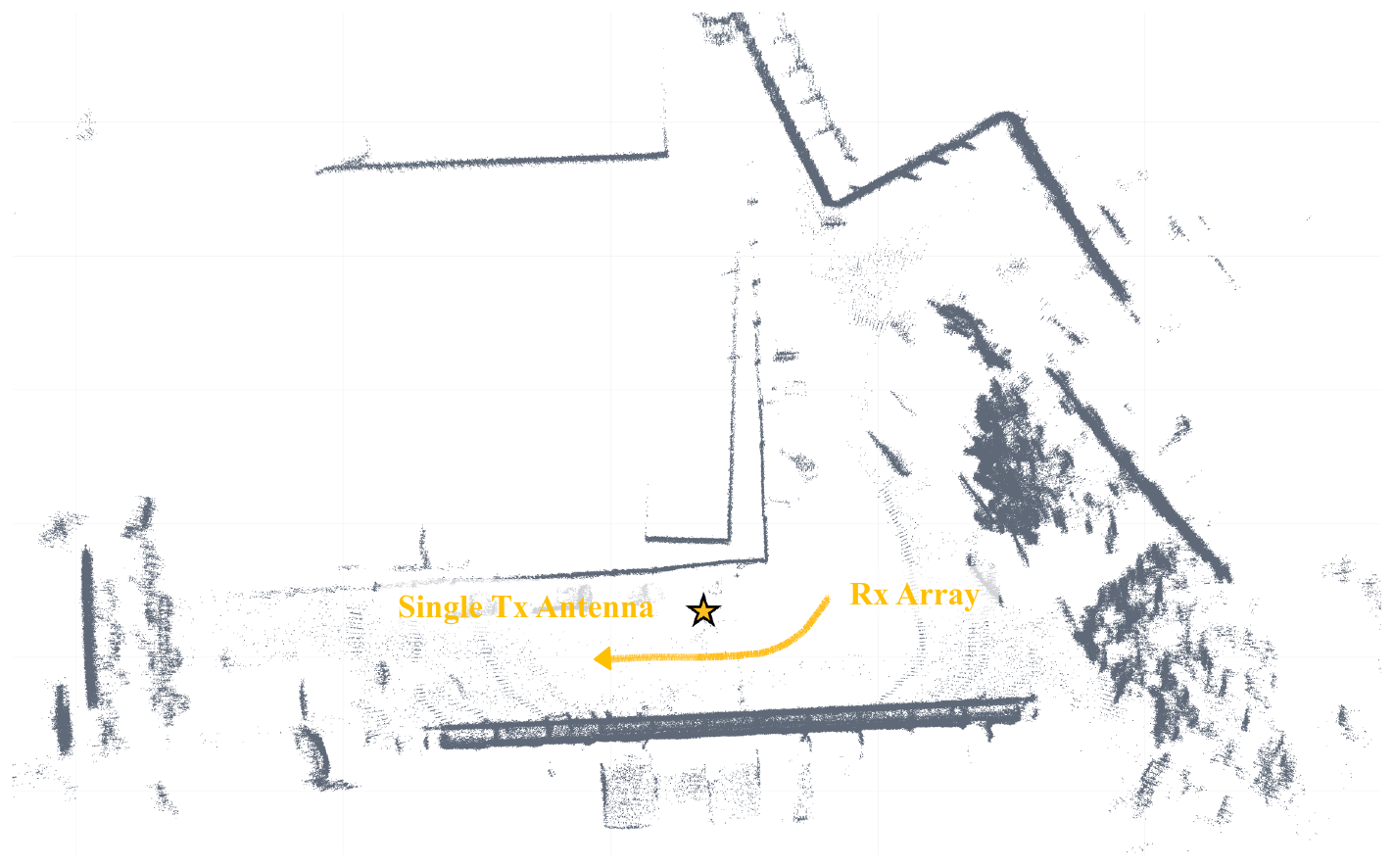}
		\caption{Global point-cloud map of the measurement environment, with the fixed single-antenna node and the measured trajectory of the moving array node shown in a common coordinate system.}
		\label{fig:real_scene}
	\end{figure}

	We first used the LiDAR to scan the measurement environment to construct a global 3D point-cloud map. During measurement, successive LiDAR scans and IMU observations were registered to this global map to recover the Rx array trajectory and its orientation associated with each channel snapshot. Fig.~\ref{fig:real_scene} shows the fixed Tx location and the Rx trajectory within the reconstructed global 3D point-cloud map. The measured trajectory contains 360 channel snapshots.

	With a vertically polarized Tx, the measurement channel at snapshot $s$ consists of $L_s$ MPCs. Each MPC is characterized by its delay $\tau_l$, Doppler frequency $\nu_l$, azimuth and elevation of arrival $(\phi_l,\theta_l)$, and complex gains for horizontal and vertical receive polarizations $(\gamma_{\mathrm{H},l},\gamma_{\mathrm{V},l})$, collected as $\boldsymbol{\Theta}_l=[\tau_l,\nu_l,\phi_l,\theta_l,\gamma_{\mathrm{H},l},\gamma_{\mathrm{V},l}]^{\mathsf T}$. The measurement channel transfer function is expressed as
	\begin{equation}
		\begin{aligned}
			H(f,s,m)
			={}& b_{\mathrm{sys}}(f)
			\sum_{l=1}^{L_s}
			\mathbf{b}_m^{\mathsf T}(\phi_l,\theta_l,f)
			\begin{bmatrix}
				\gamma_{\mathrm{H},l}\\
				\gamma_{\mathrm{V},l}
			\end{bmatrix}
			\\
			&\times e^{-j2\pi f\tau_l}
			e^{j2\pi\nu_l t_{s,m}}
			+ N(f,s,m),
		\end{aligned}
		\label{eq:measured_channel_model}
	\end{equation}
	where $f$ and $m$ denote the frequency and receive-port index, respectively. The vector $\mathbf{b}_m(\phi_l,\theta_l,f)\in\mathbb{C}^{2\times1}$ denotes the calibrated polarimetric response of port $m$, $b_{\mathrm{sys}}(f)$ is the back-to-back system response, $t_{s,m}$ is the acquisition time of port $m$ in snapshot $s$, and $N(f,s,m)$ is additive white Gaussian noise.

\begin{figure}[!t]
		\centering
		\includegraphics[width=\linewidth]{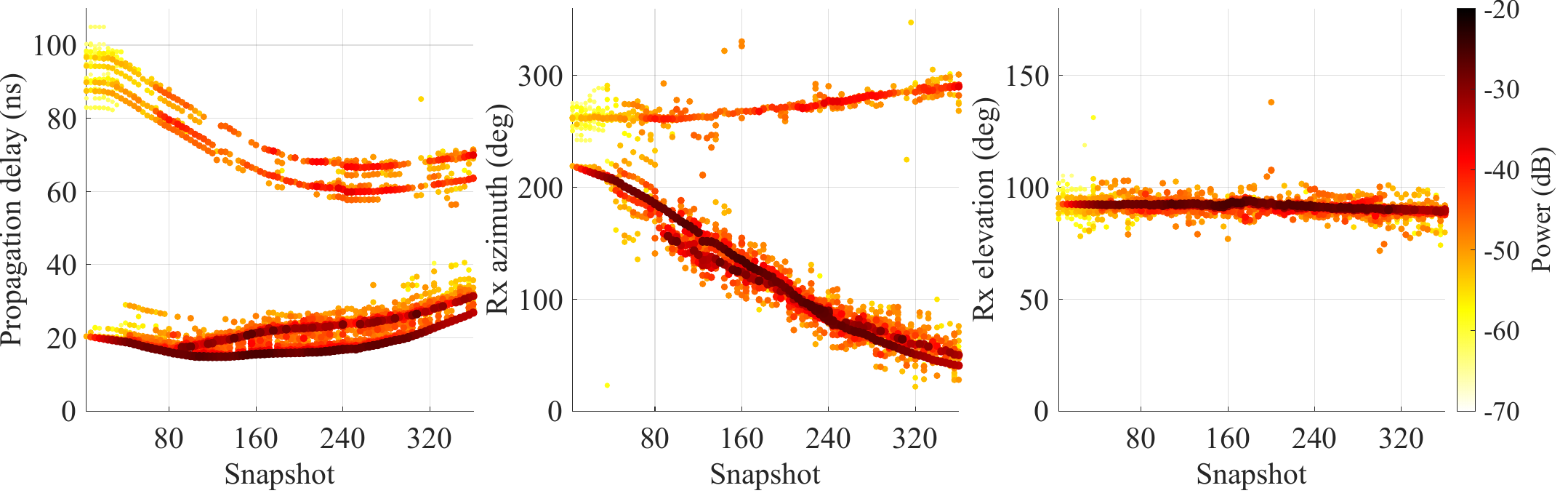}
		\caption{Evolution of the estimated MPCs along the measured Rx trajectory.}
		\label{fig:two}
	\end{figure}

		The MPC parameters $\boldsymbol{\Theta}=[\boldsymbol{\Theta}_1,\ldots,\boldsymbol{\Theta}_{L_s}]$ are estimated based on the space-alternating generalized expectation-maximization (SAGE) principle.
		The estimated arrival directions are transformed into the global coordinate system using the IMU-derived array orientation. Fig.~\ref{fig:two} shows the evolution of the resulting delays, path powers, and global arrival angles along the Rx trajectory.

	\section{Results and Discussion}    \label{lab:experiment}

	This section describes the experimental settings and evaluates GNN pretraining, overall performance, and Sim2Real generalization, followed by an ablation study.

	\subsection{Experimental Settings}

	\subsubsection{Dataset and Training Settings}

	The simulated dataset is partitioned at the map level into 150 training maps and 30 validation maps, with all links and trajectories from the validation maps excluded from simulation pretraining to evaluate generalization performance on unseen maps.
	The 360-snapshot measurement trajectory is used only for the Sim2Real evaluation in Section~IV-D, where different fractions of measured snapshots are used either to fine-tune the simulation-pretrained network or to train the network from scratch.
	Table~\ref{tab:hyperparameters} summarizes the simulation pretraining and measurement-data fine-tuning settings.

	\begin{table}[t]
		\centering
		\caption{Training Hyperparameters}
		\label{tab:hyperparameters}
		\begin{tabular}{lc}
			\toprule
			Training hyperparameter & Setting \\
			\midrule
			\multicolumn{2}{l}{\emph{Simulation-data pretraining}} \\
			Batch size & 1 \\
			PAS-guided GNN pretraining epochs & $20$ \\
			End-to-end simulation training epochs & $100$ \\
			Optimizer & AdamW \\
			GNN pretraining learning rate & $1\times10^{-5}$ \\
			End-to-end learning rate & $1\times10^{-5}$ \\
			Learning rate for parameters in~\eqref{eq:alpha} & $1\times10^{-6}$ \\
			\midrule
			\multicolumn{2}{l}{\emph{Measurement-data fine-tuning}} \\
			Batch size & $1$ \\
			Fine-tuning epochs & $50$ \\
			Optimizer & AdamW \\
			Fine-tuning learning rate & $1\times10^{-5}$ \\
			Trainable parameters & All network parameters \\
			\bottomrule
		\end{tabular}
	\end{table}

	\subsubsection{Performance Metric}

	For each Tx--Rx sample, the DETR-style decoder outputs $N$ path queries. The $i$th query contains a path-existence confidence $c_i$ and a predicted multipath-component (MPC) vector $\hat{\mathbf{x}}_i=[\hat{\tau}_i,\hat{p}_i,\hat{\phi}_i,\hat{\theta}_i]$. In all experiments, only queries satisfying $c_i>0.4$ are retained as predicted MPCs.

	For a retained prediction $i$ and a ground-truth path $j$, the delay, power, and arrival-direction discrepancies are defined as $\Delta\tau_{ij}=|\hat{\tau}_i-\tau_j|$, $\Delta p_{ij}=|\hat p_i^{\mathrm{dB}}-p_j^{\mathrm{dB}}|$, and $\Delta\Omega_{ij}=\arccos(\hat{\mathbf d}_i^{\mathsf T}\mathbf d_j)$, respectively, where $\hat{\mathbf d}_i$ and $\mathbf d_j$ are the predicted and ground-truth unit arrival-direction vectors. A pair is eligible for matching only when $\Delta\tau_{ij}\leq g_\tau$ and $\Delta\Omega_{ij}\leq g_\Omega$, with $g_\tau=100\,\mathrm{ns}$ and $g_\Omega=60^\circ$. The matching cost is defined as
	\begin{equation}
		C_{ij}
		=\frac{\Delta\tau_{ij}}{s_\tau}
		+\frac{\Delta p_{ij}}{s_p}
		+\frac{\Delta\Omega_{ij}}{s_\Omega},
	\end{equation}
	where $s_\tau=1000\,\mathrm{ns}$ and $s_p=60\,\mathrm{dB}$ are selected according to the dataset's delay and power ranges, while $s_\Omega=180^\circ$ corresponds to the maximum separation between two arrival directions.
	These scales normalize the parameter errors for Hungarian matching, which establishes one-to-one associations among eligible pairs.

	Let $\mathcal{M}$ denote the accepted matching set, and let $N_{\mathrm{pred}}$ and $N_{\mathrm{gt}}$ be the numbers of confidence-filtered predictions and ground-truth paths. We define $\mathrm{TP}=|\mathcal{M}|$, $\mathrm{FP}=N_{\mathrm{pred}}-\mathrm{TP}$, and $\mathrm{FN}=N_{\mathrm{gt}}-\mathrm{TP}$.
	The path-detection F1 score, MDR, and FAR are given by
	\begin{equation}
		\scalebox{0.85}{$\displaystyle
			\mathrm{F1}=\frac{2\mathrm{TP}}{2\mathrm{TP}+\mathrm{FP}+\mathrm{FN}},\quad
			\mathrm{MDR}=\frac{\mathrm{FN}}{\mathrm{TP}+\mathrm{FN}},\quad
			\mathrm{FAR}=\frac{\mathrm{FP}}{\mathrm{TP}+\mathrm{FP}}$}.
	\end{equation}
	An ineligible or unassigned path is therefore penalized through MDR/FAR rather than contaminating the regression error. For each parameter $x\in\{\tau,p,\phi,\theta\}$, NMSE is computed only over the accepted set $\mathcal{M}$:
	\begin{equation}
		\mathrm{NMSE}_x=\frac{\sum_{(i,j)\in\mathcal{M}}(\hat{x}_i-x_j)^2}
		{\sum_{(i,j)\in\mathcal{M}}x_j^2},
	\end{equation}
	with circular wrapping for azimuth.

	In addition, to evaluate the multipath parameter generation performance from both temporal and spatial perspectives, the cosine similarities of the PDPs and the PAS are further adopted as evaluation metrics. The PDPs represent the delay-domain power distribution under a given system bandwidth, while the PAS characterizes the angular-domain power distribution.

	The cosine similarity is defined as
	\begin{equation}
		\mathrm{CosSim}(\mathbf{s}, \hat{\mathbf{s}}) =
		\frac{\mathbf{s}^{\top}\hat{\mathbf{s}}}
		{\|\mathbf{s}\|_2 \, \|\hat{\mathbf{s}}\|_2},
	\end{equation}
	where $\mathbf{s}$ and $\hat{\mathbf{s}}$ are the ground-truth and predicted PDP or PAS vectors in linear power. These set-level similarities use all predictions retained by the $0.4$ confidence threshold, without applying the matching gates, so misplaced or unmatched energy remains penalized.

	\subsection{GNN Pretraining} \label{pretraining}

	\begin{figure}[tbp]
		\centering
		\subfloat[]{%
			\includegraphics[width=0.46\linewidth]{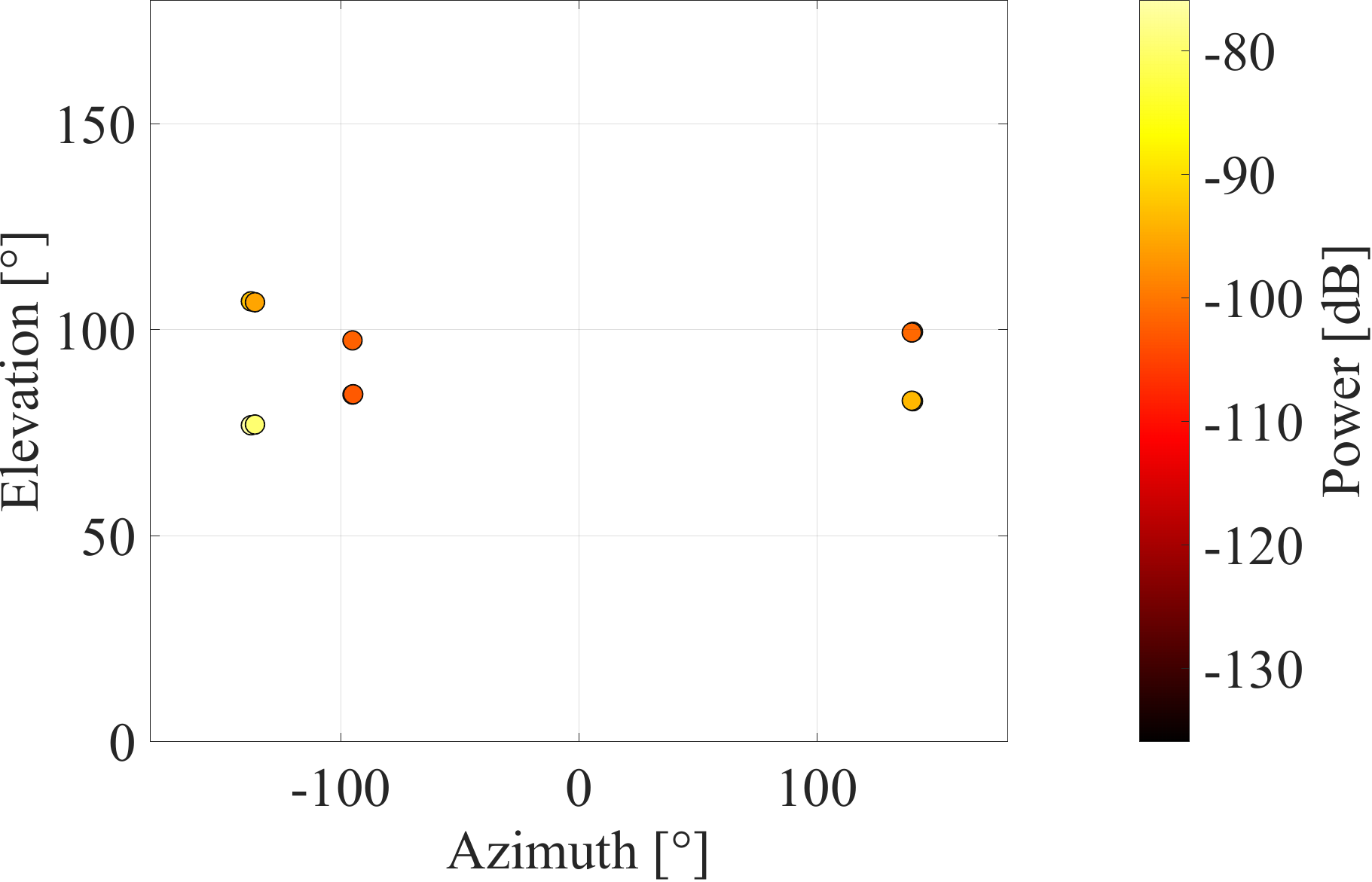}
			\label{fig:pas_discrete}
		}%
		\hspace{0.03\linewidth}%
		\subfloat[]{%
			\includegraphics[width=0.46\linewidth]{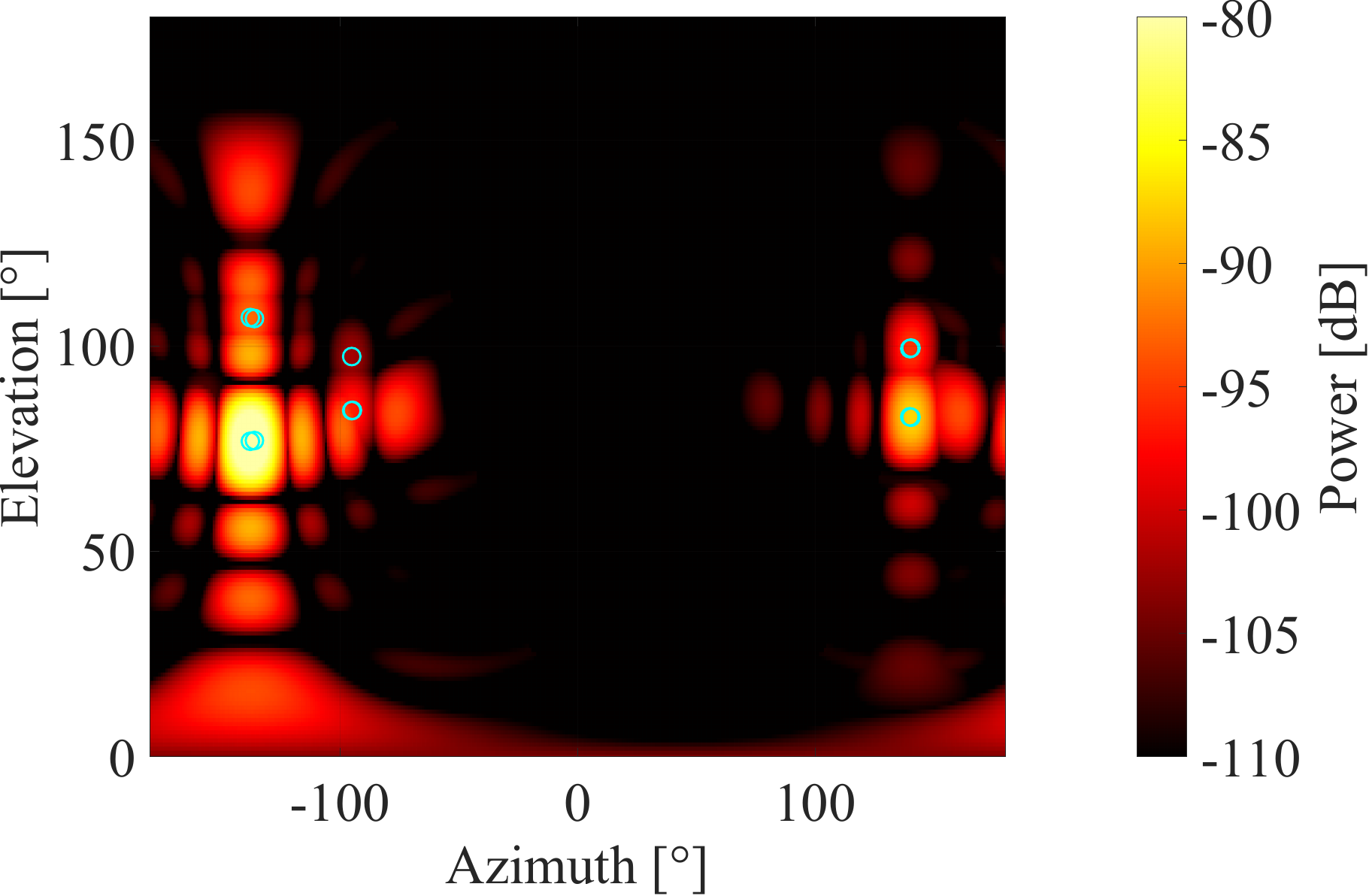}
			\label{fig:pas_upa}
		}
		\caption{Visualization of PAS generation. (a) Original multipath components. (b) PAS filtered by an 8$\times$8 half-wavelength-spaced UPA response.}
		\label{fig:expand_pas}
	\end{figure}

	The GNN is pretrained to predict a physically smoothed PAS from the discrete MPCs in Fig.~\ref{fig:expand_pas}(a). For each path, an $N\times N$ half-wavelength-spaced UPA is aligned with its angle of arrival, giving
	\begin{equation}
		\scalebox{0.9}{$\displaystyle
			P(\theta,\phi)=\sum_{q=1}^{N_p}p_q
			D_N(\psi_{u,q})D_N(\psi_{v,q}),\quad
			D_N(\psi)=\left|\frac{\sin(N\psi/2)}{N\sin(\psi/2)}\right|^2$},
		\label{eq:pas_upa}
	\end{equation}
	where $\psi_{a,q}=kd\,\mathbf{s}(\theta,\phi)^{\mathrm T}\mathbf{a}_q$, $a\in\{u,v\}$; $p_q$ is the path power, $k=2\pi/\lambda$, $d=\lambda/2$, $\mathbf{s}(\theta,\phi)$ is the observation direction, and $\mathbf{u}_q,\mathbf{v}_q$ span the local UPA plane. We use the 8$\times$8 UPA response in Fig.~\ref{fig:expand_pas}(b), discretize it on the GNN angular grid, and minimize the MSE between the predicted and target PAS. Pretraining achieves an average NMSE of 0.0231; the parameters in~\eqref{eq:alpha} then use a reduced learning rate during end-to-end training to preserve the learned directional representation.

	\subsection{Simulation Pretraining Performance and Comparison}

	\begin{figure}[!t]
		\centering
		\subfloat[]{\includegraphics[width=\columnwidth]{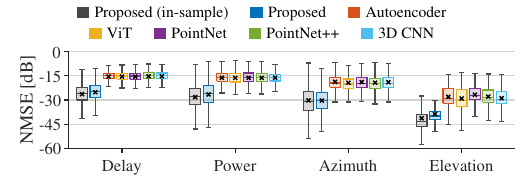}}
		\vspace{-0.5mm}
		\subfloat[]{\includegraphics[width=\columnwidth]{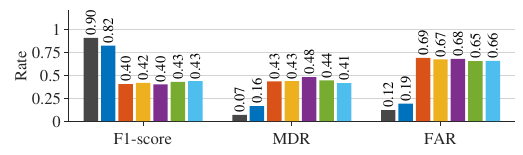}}
		\vspace{-0.5mm}
		\subfloat[]{\includegraphics[width=\columnwidth]{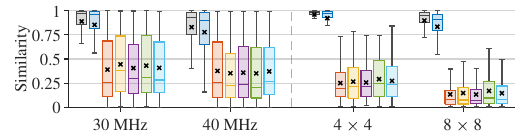}}
		\caption{Comparison with generic feature extractors. (a) Multipath parameter NMSE. (b) Path-detection F1 score, MDR, and FAR. (c) PDP and PAS cosine similarities at the indicated bandwidths and UPA sizes, respectively. Black crosses indicate means.}
		\label{fig:baseline}
	\end{figure}

	\begin{figure*}[tbp]
		\centering

		\subfloat[]{\includegraphics[width=0.18\linewidth]{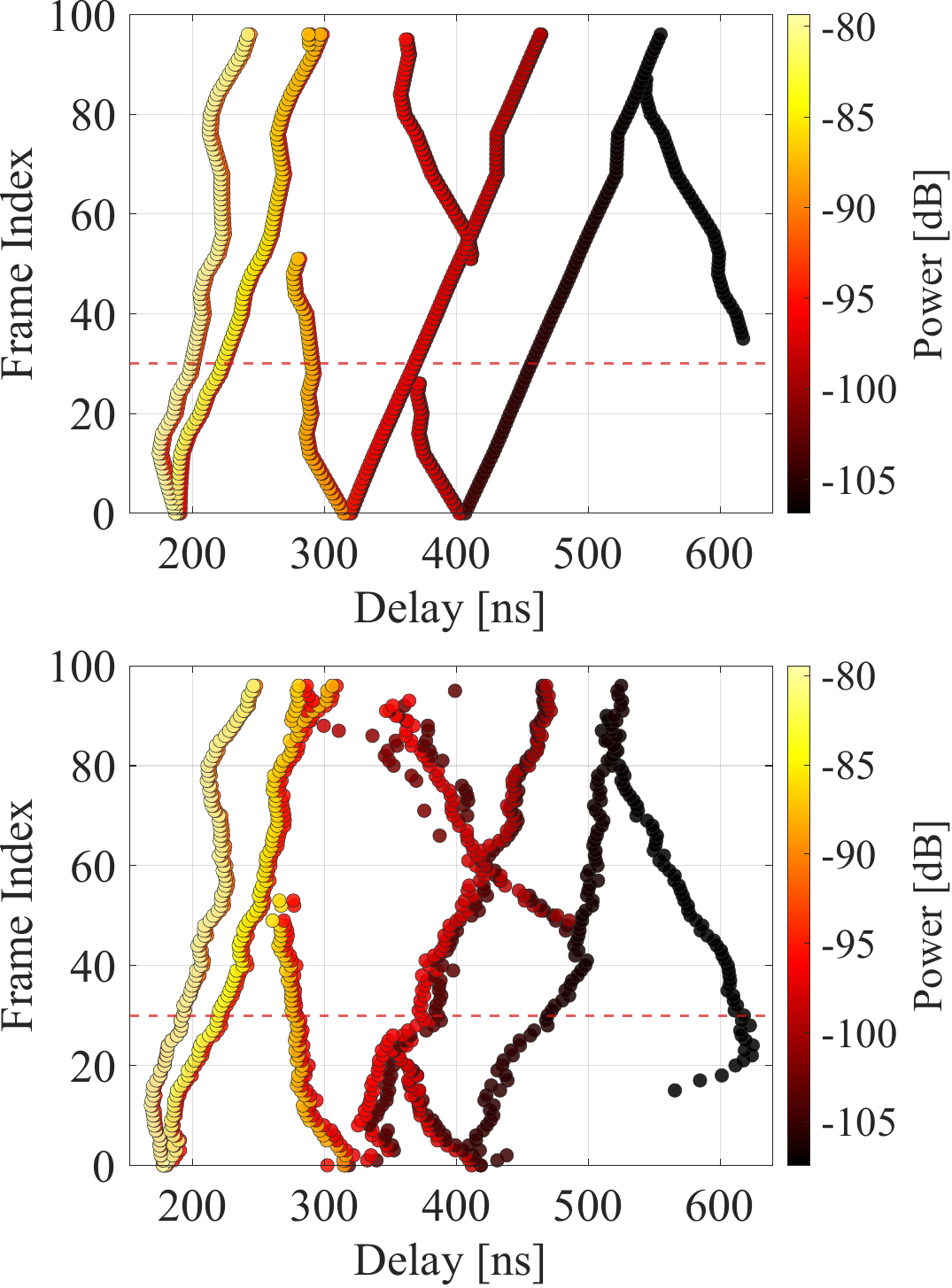}} \hfill
		\subfloat[]{\includegraphics[width=0.18\linewidth]{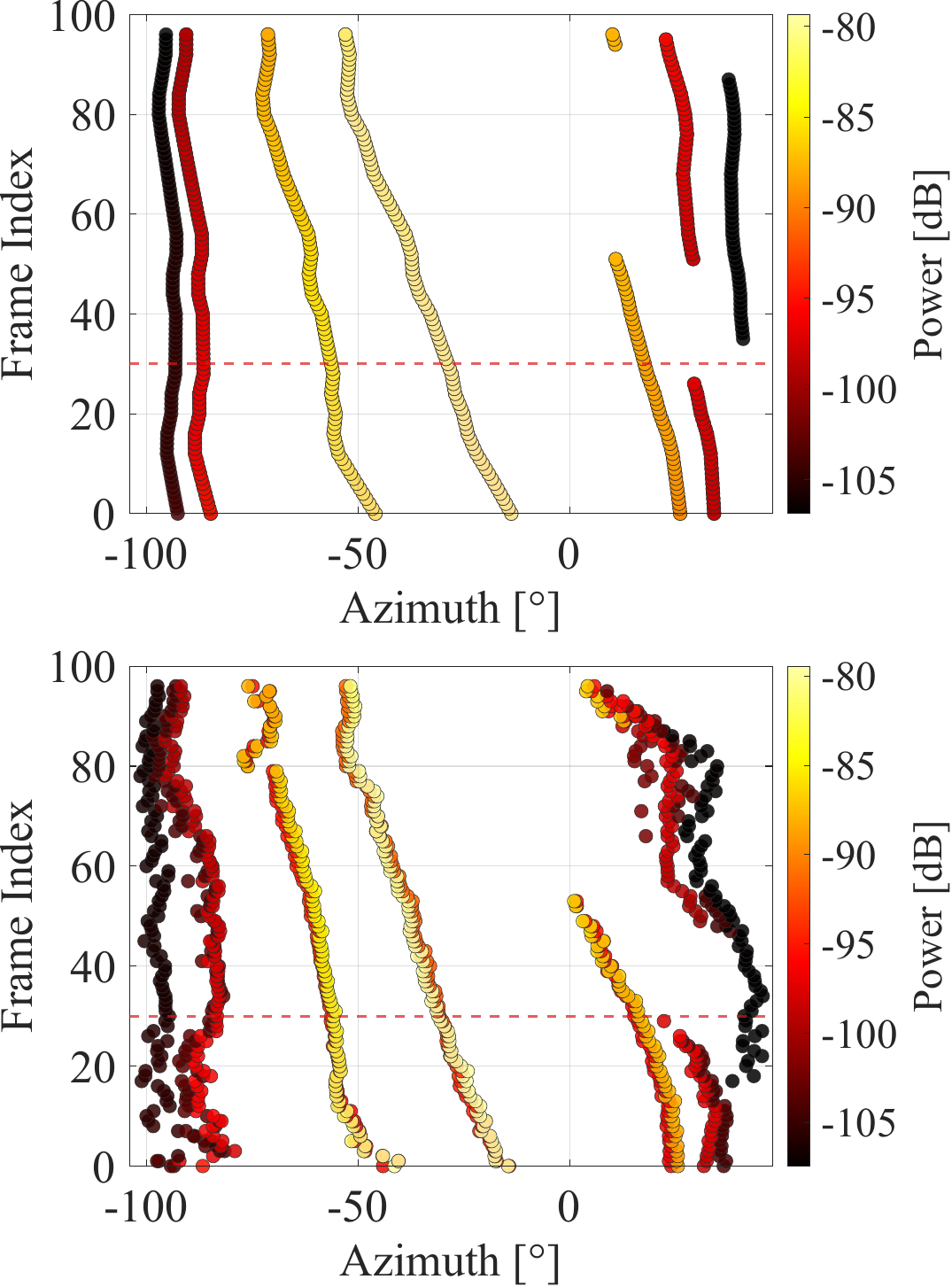}} \hfill
		\subfloat[]{\includegraphics[width=0.18\linewidth]{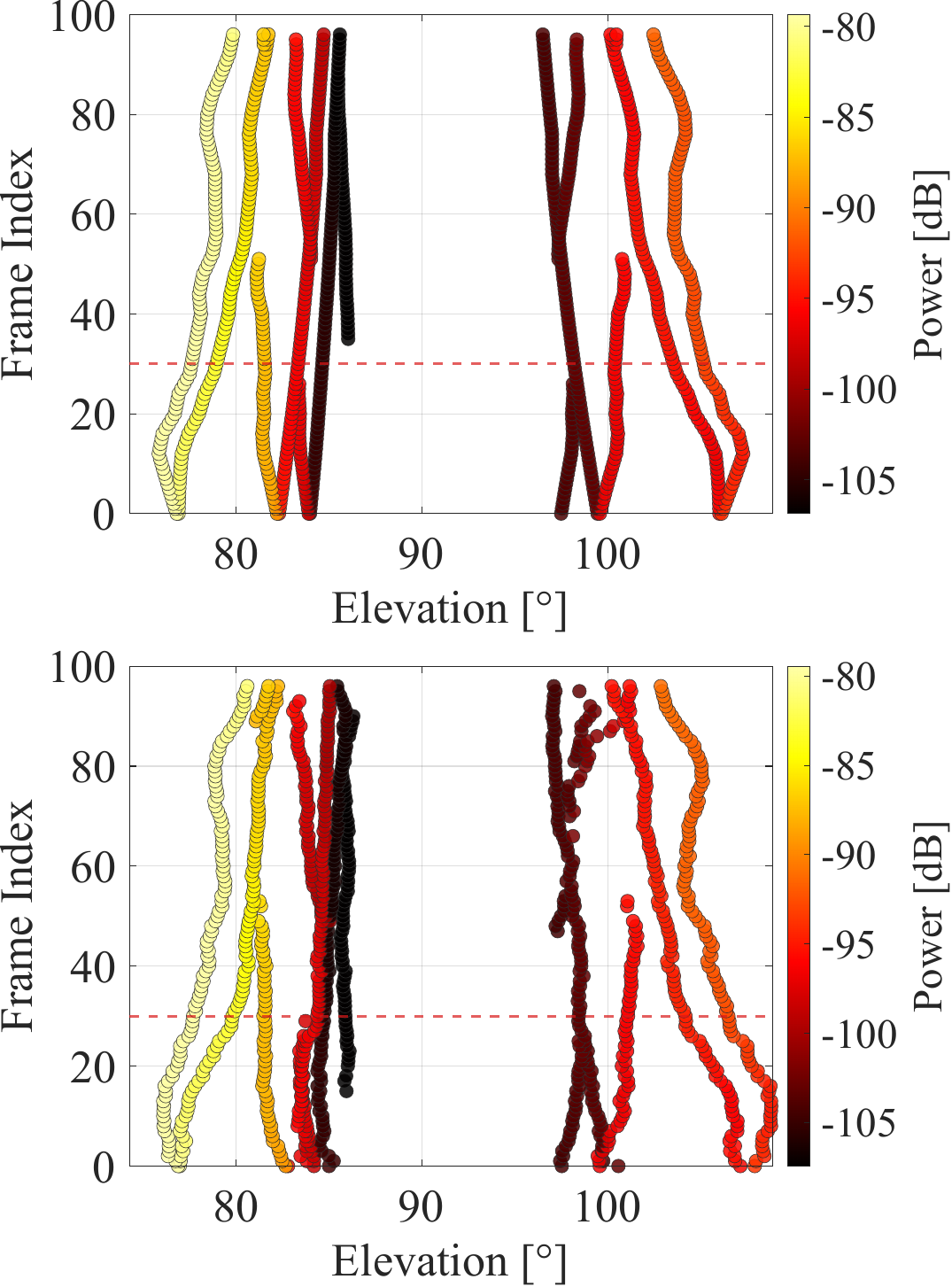}} \hfill
		\subfloat[]{\includegraphics[width=0.18\linewidth]{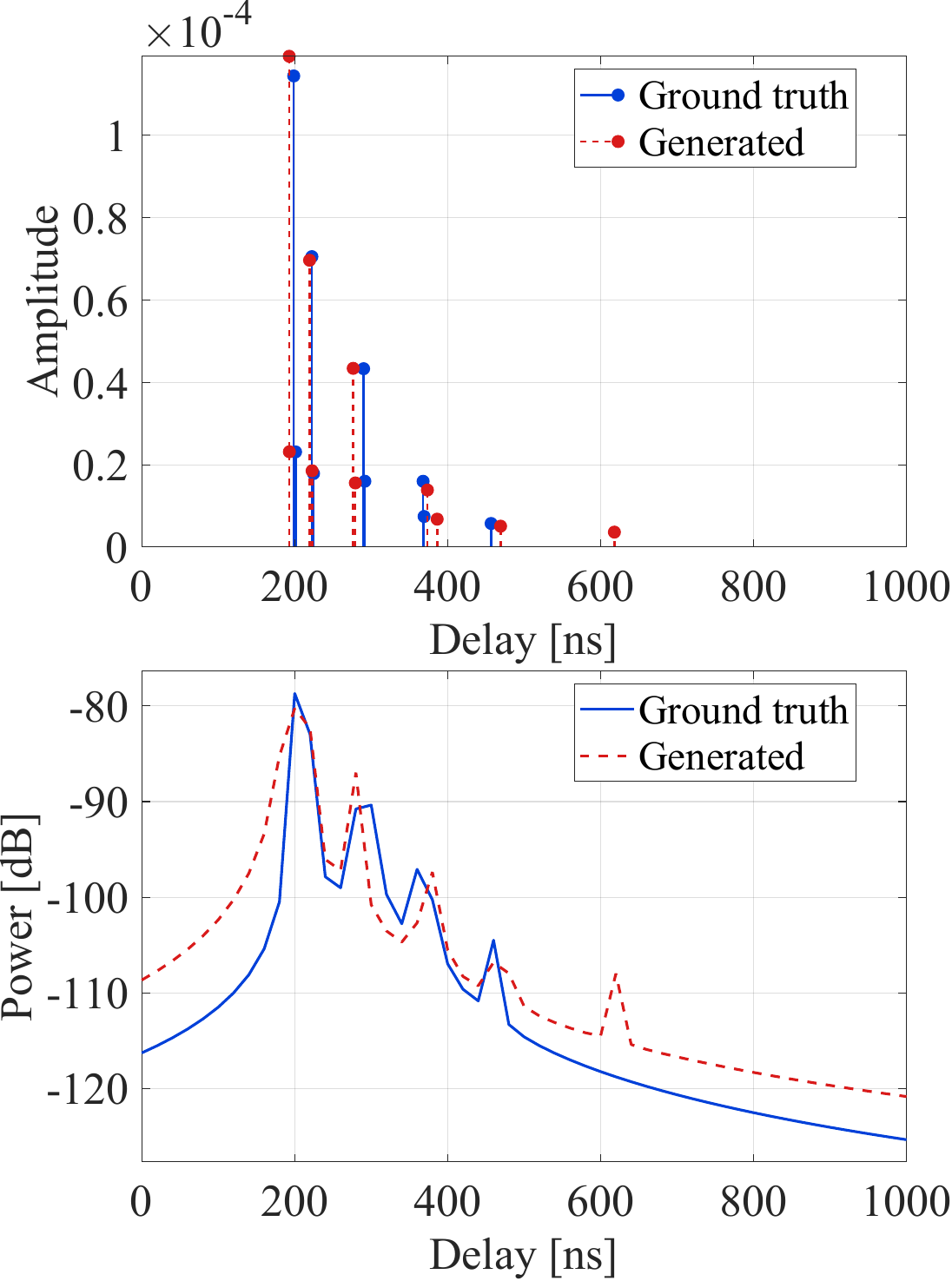}} \hfill
		\subfloat[]{\includegraphics[width=0.18\linewidth]{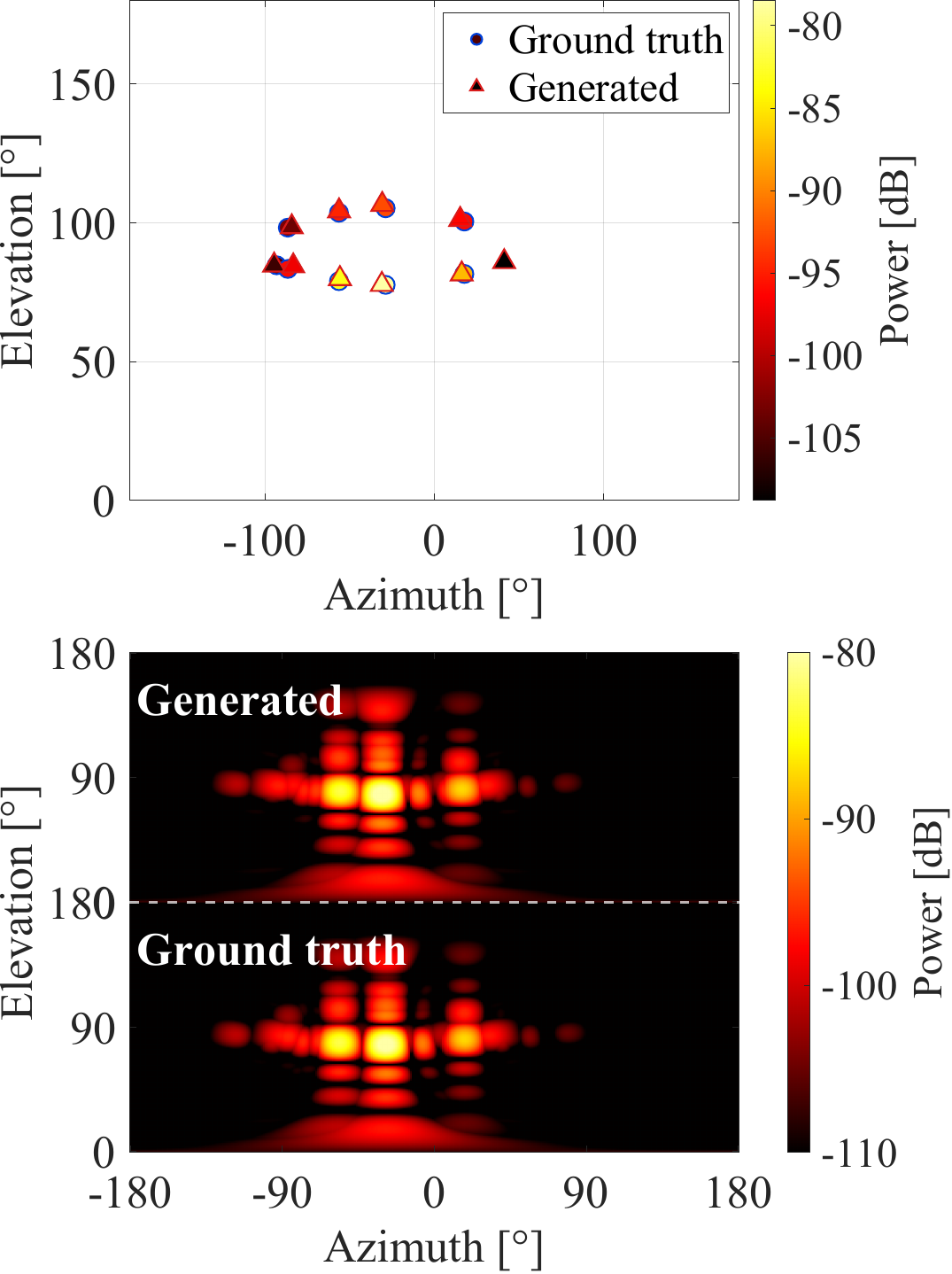}}

		\caption{WiPEM performance on training and unseen maps, with comparisons against generic feature extractors on the unseen maps. (a)--(c) Predicted and ground-truth parameter evolution. (d)--(e) Power-delay and power-angle comparisons at the 30th frame.}
		\label{fig:baseline_visi}
	\end{figure*}

	To validate the effectiveness and superiority of the proposed GNN-based environmental feature extraction module in multipath parameter generation tasks, five representative generic feature extraction methods are selected for comparison, including a convolutional neural network (CNN)-based autoencoder~\cite{ronneberger2015u}, ViT~\cite{dosovitskiy2020image}, PointNet~\cite{qi2017pointnet}, PointNet++~\cite{qi2017pointnet++}, and 3D CNN~\cite{tran2015learning}.
	In the experiments, the proposed GNN-based environmental feature extraction module is replaced by each of the aforementioned generic feature extractors.
	Specifically, the autoencoder and ViT take two-dimensional top-view height grids as input, PointNet and PointNet++ operate on point-cloud coordinates, and the 3D CNN uses voxelized three-dimensional scene grids.

	Fig.~\ref{fig:baseline}(a) compares the parameter NMSEs of matched paths. WiPEM achieves delay, power, azimuth, and elevation NMSEs of $-21.31$, $-24.98$, $-25.19$, and $-35.04$\,dB, respectively, improving on the best baseline for each parameter by 5.83--8.74\,dB. For path detection, Fig.~\ref{fig:baseline}(b) shows that WiPEM achieves a higher F1 score (0.82) and lower MDR (0.16) and FAR (0.19) than all baselines. Fig.~\ref{fig:baseline}(c) further shows that WiPEM achieves mean cosine similarities of 0.8548 for the PDP at 30\,MHz and 0.8351 for the PAS with an $8\times8$ UPA.
	In contrast, methods based on general-purpose feature extraction networks exhibit limited performance, as the extracted environment features do not sufficiently capture the underlying channel multipath propagation properties. This leads to significant performance degradation.
	Fig.~\ref{fig:baseline_visi} further shows that predicted MPCs evolve continuously and remain consistent along the Tx--Rx trajectory, demonstrating the ability of WiPEM to maintain spatial consistency in the generated channel parameters.
	Additionally, compared with the in-sample results, WiPEM's NMSE on unseen maps increases by only 1.81 dB on average across delay, power, azimuth, and elevation. The path-detection F1 score and the mean PDP and PAS cosine similarities decrease by approximately 0.08, 0.04, and 0.06, respectively. These modest declines indicate that WiPEM retains most of its performance on unseen simulated maps, suggesting that it learns the foundation capability of extracting transferable multipath features consistent with physical propagation constraints.

	\begin{figure}[!t]
		\centering

		\subfloat[]{\includegraphics[width=\columnwidth]{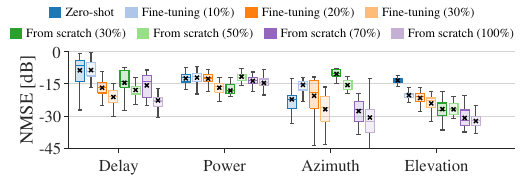}}
		\vspace{-0.5mm}
		\subfloat[]{\includegraphics[width=\columnwidth]{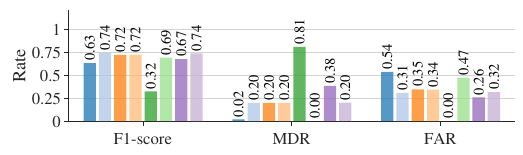}}
		\vspace{-0.5mm}
		\subfloat[]{\includegraphics[width=\columnwidth]{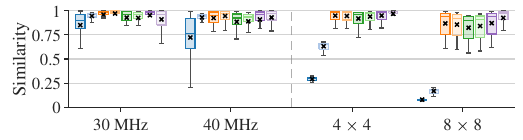}}

		\caption{Sim2Real performance for zero-shot transfer, fine-tuning, and training from scratch. An $x\%$ label denotes training or fine-tuning on the first $x\%$ of the trajectory. Evaluation uses the last 30\% of the measurement trajectory, except for the 100\% from-scratch reference, which is trained and evaluated on the full trajectory. (a) Gated-matching NMSE. (b) Path-detection F1 score, MDR, and FAR. (c) PDP and PAS cosine similarities at the indicated bandwidths and UPA sizes, respectively. Black crosses indicate means.}
		\label{fig:sim2real}
	\end{figure}

	\begin{figure*}[tbp]
		\centering

		\subfloat[]{\includegraphics[width=0.18\linewidth]{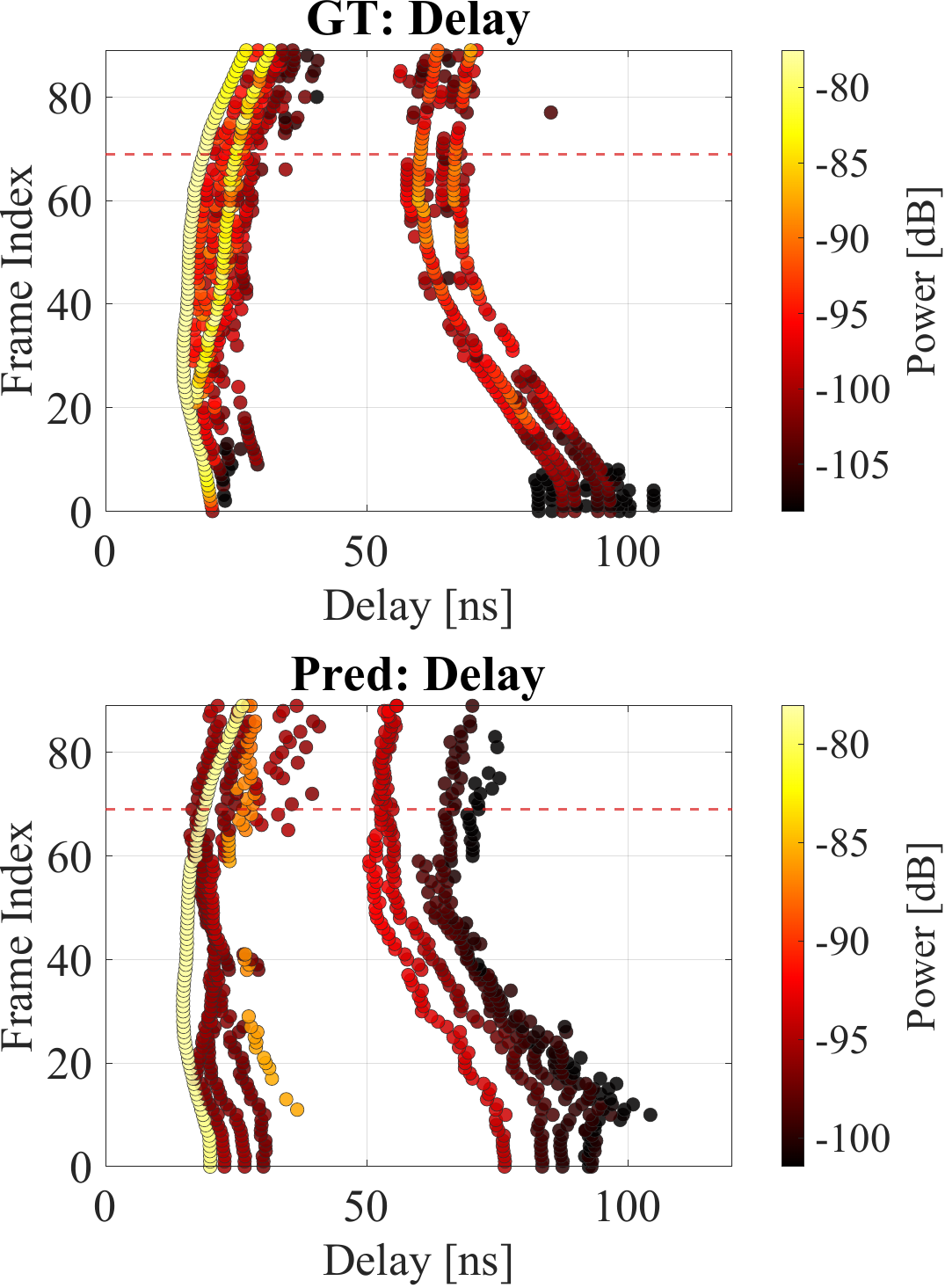}} \hfill
		\subfloat[]{\includegraphics[width=0.18\linewidth]{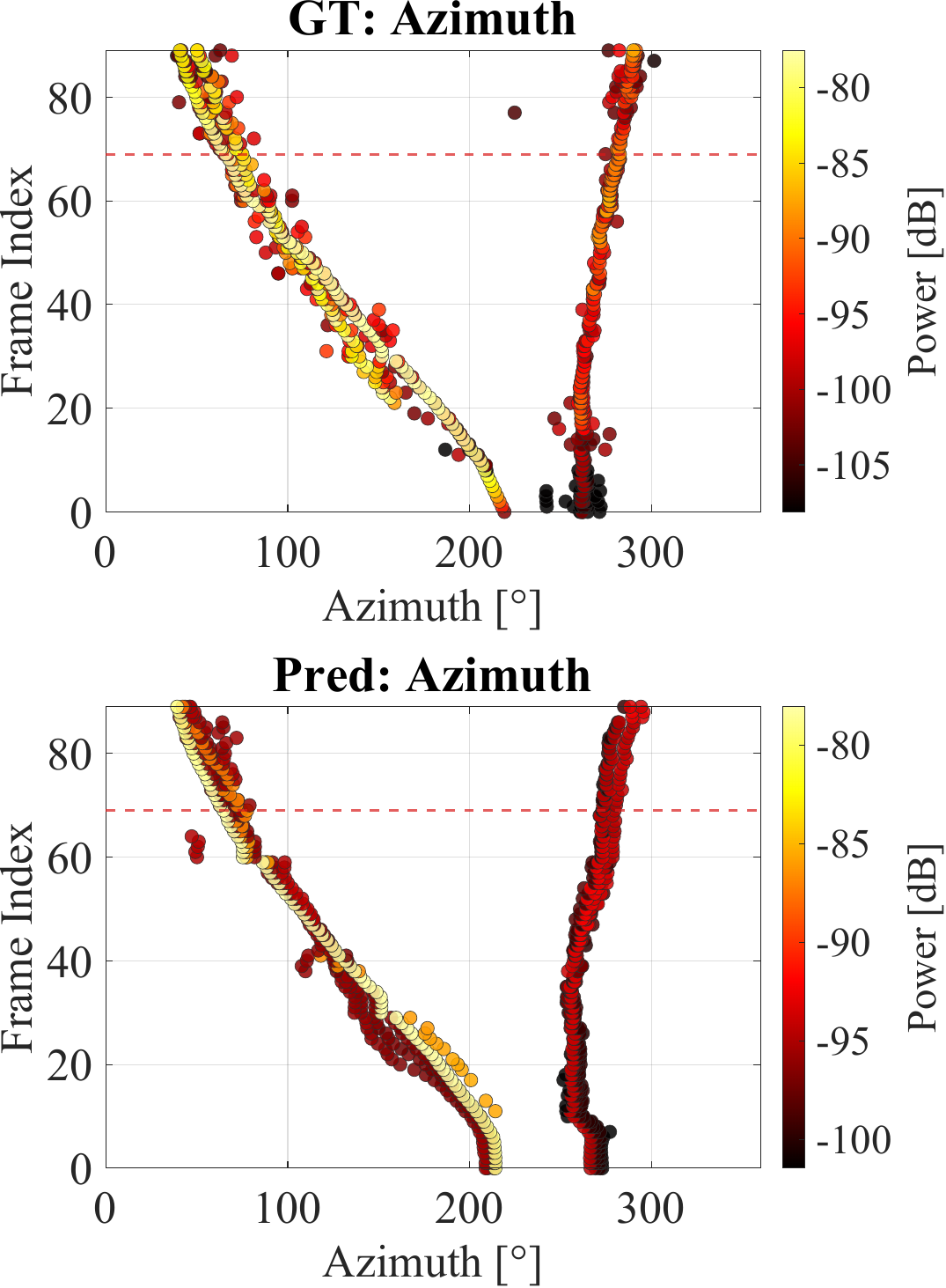}} \hfill
		\subfloat[]{\includegraphics[width=0.18\linewidth]{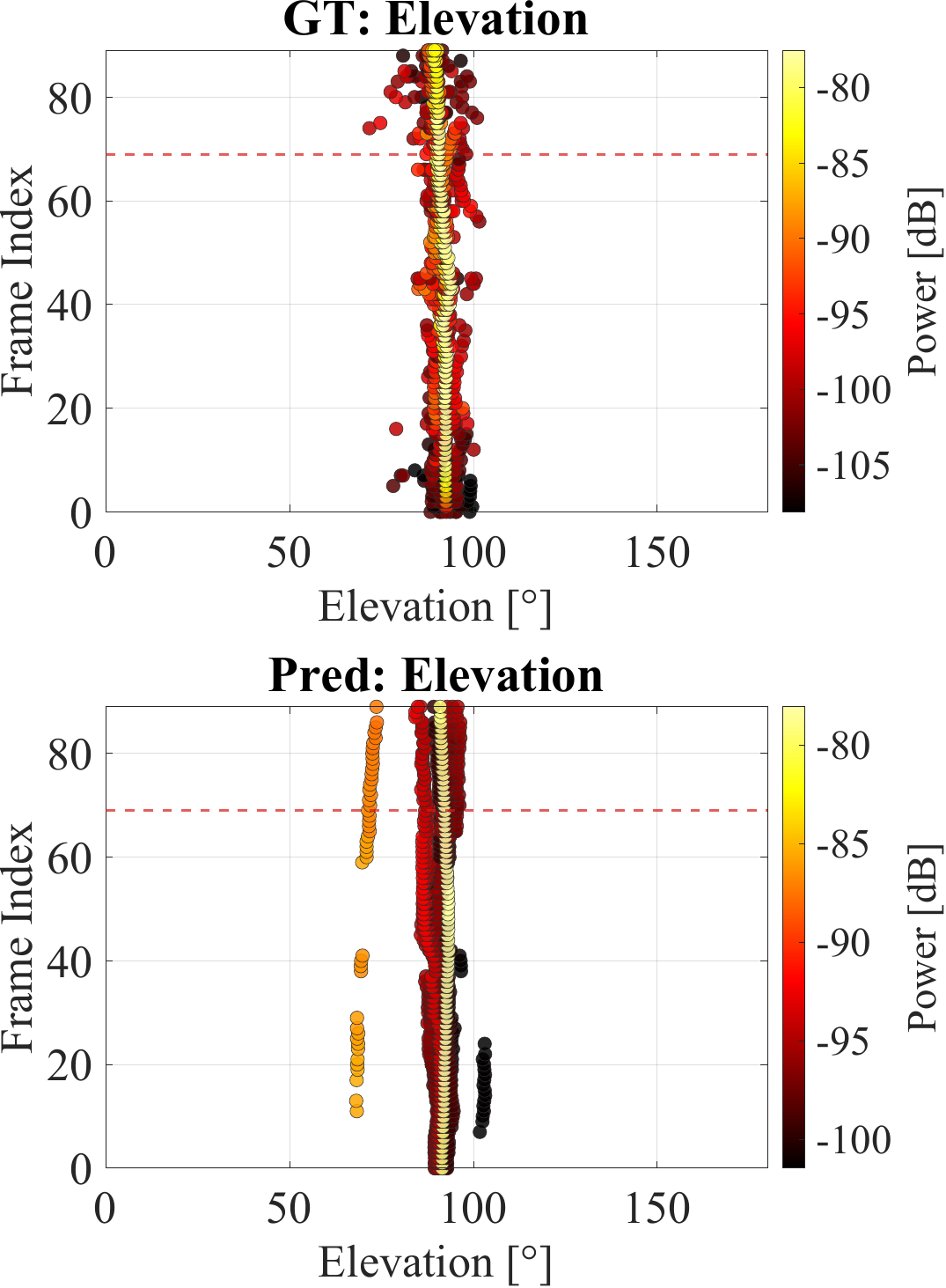}} \hfill
		\subfloat[]{\includegraphics[width=0.18\linewidth]{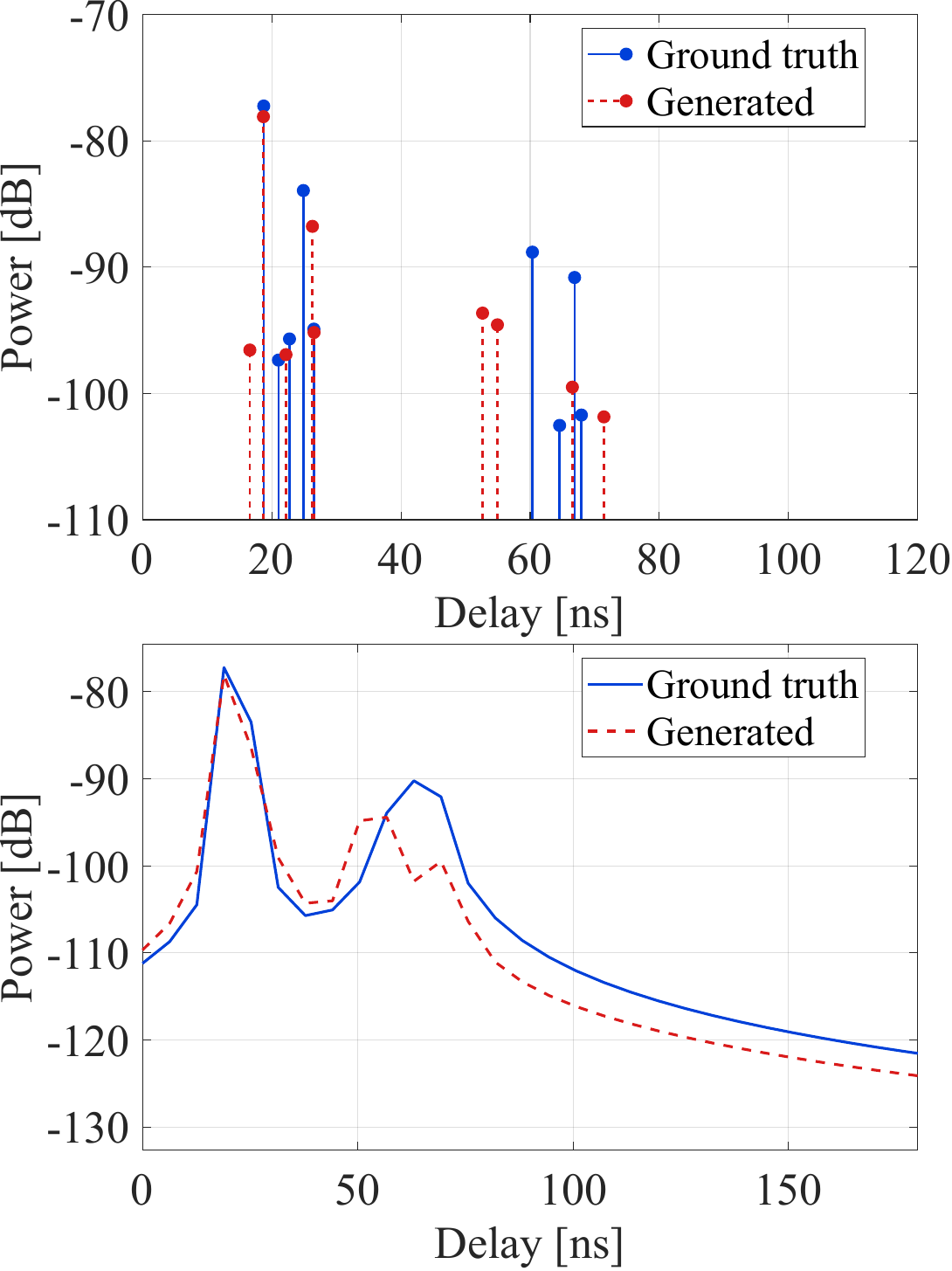}} \hfill
		\subfloat[]{\includegraphics[width=0.18\linewidth]{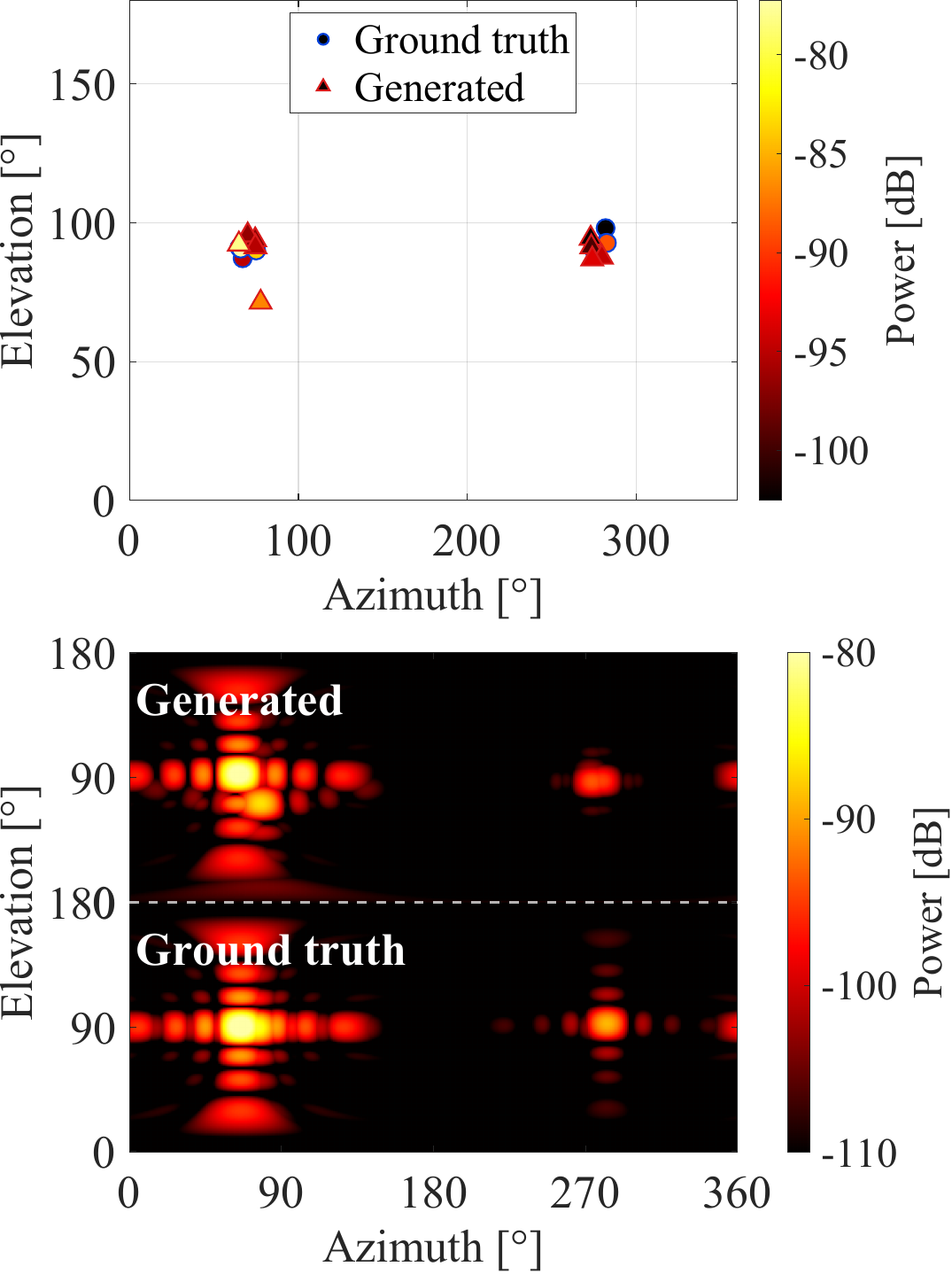}}

		\caption{Sim2Real multipath generation after fine-tuning on the first 30\% of the measured trajectory. (a)--(c) Evolution of the generated and measured delay, azimuth, and elevation, respectively. (d) Power-delay stem plots and PDPs at a representative held-out snapshot. (e) Power-angle scatter plots and PASs at the same snapshot.}
		\label{fig:sim2real_trajectory}
	\end{figure*}

	\subsection{Sim2Real Adaption Performance}

	We evaluate eight configurations to assess Sim2Real generalization and the necessity of pretraining.
		In the zero-shot setting, the simulation-pretrained model is evaluated on the last 30\% of the measured snapshots without adaptation.
		For fine-tuning, we use the first 10\%, 20\%, or 30\% of the trajectory. For training from scratch, we use the first 10\%, 50\%, or 70\%. For each case, the training snapshots form a contiguous segment rather than a random sample, and evaluation uses the same last 30\% of the measured snapshots.
		We also train and evaluate WiPEM from scratch on the entire measured trajectory to provide an in-sample performance reference.

		The zero-shot results as shown in Fig.~\ref{fig:sim2real} reveal a pronounced Sim2Real domain gap.
		Under direct zero-shot transfer, the path-detection F1 score drops to 0.63, while the mean delay, power, and elevation NMSEs deteriorate to \(-8.66\), \(-12.41\), and \(-13.34\)\,dB, respectively. This performance degradation highlights the gap between simulated and measurement channels.
		At the environment level, the simulated and measurement scenes differ in spatial scale and geometric complexity. At the channel level, simplified propagation mechanisms and electromagnetic assumptions in RT lead to channel characteristics that cannot be reproduced completely by simulation. These discrepancies make direct zero-shot transfer difficult.

		Increasing the fine-tuning training fraction from 10\% to 30\% reduces the mean NMSEs of delay, power, and arrival angles and improves the cosine similarities of both PDPs and PASs. With only the first 30\% of the trajectory used for fine-tuning, WiPEM achieves a path-detection F1 score of 0.72 on the evaluation segment. The mean delay, power, azimuth, and elevation NMSEs are $-18.98$, $-17.07$, $-20.87$, and $-21.71$\,dB, respectively. The mean cosine similarities are 0.971 for the PDP at 30\,MHz and 0.857 for the PAS with an $8\times8$ UPA.
		These results approach the performance of full-trajectory in-sample reference.
		Fig.~\ref{fig:sim2real_trajectory}(a)--(c) further shows that the generated MPCs follow the measured delay and angle evolution, while Fig.~\ref{fig:sim2real_trajectory}(d)--(e) shows that they reproduce the dominant PDP and PAS peaks at the test snapshot marked by the red dashed lines.
		By contrast, training from scratch performs poorly with limited measurement data and requires substantially more measurement data to obtain comparable results.
		Even when training on the first 70\% of the trajectory, its overall performance still falls slightly short of that achieved by fine-tuning on the first 30\% of the trajectory. This comparison suggests that simulation pretraining captures transferable physical constraints on multipath propagation, enabling WiPEM to transfer to real scenario with substantially less measurement data.

	\subsection{Ablation Study}

	\begin{figure}[tbp]
		\centering

		\subfloat[]{%
			\includegraphics[width=0.48\linewidth]{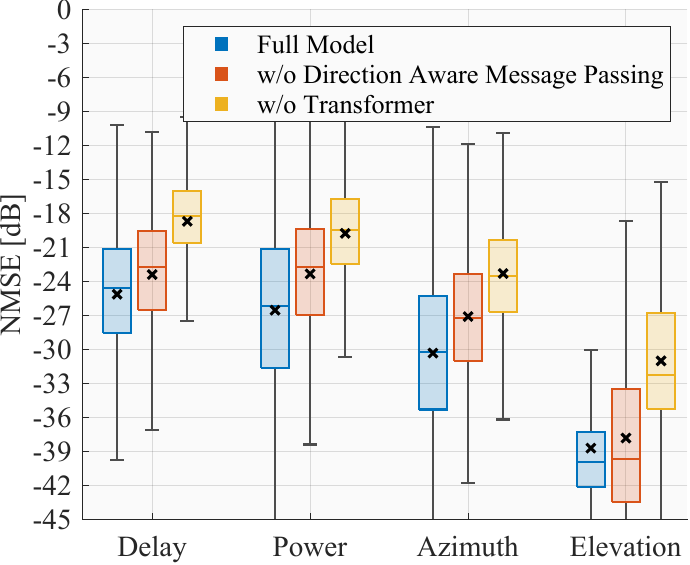}
		}%
		\hfill
		\subfloat[]{%
			\includegraphics[width=0.48\linewidth]{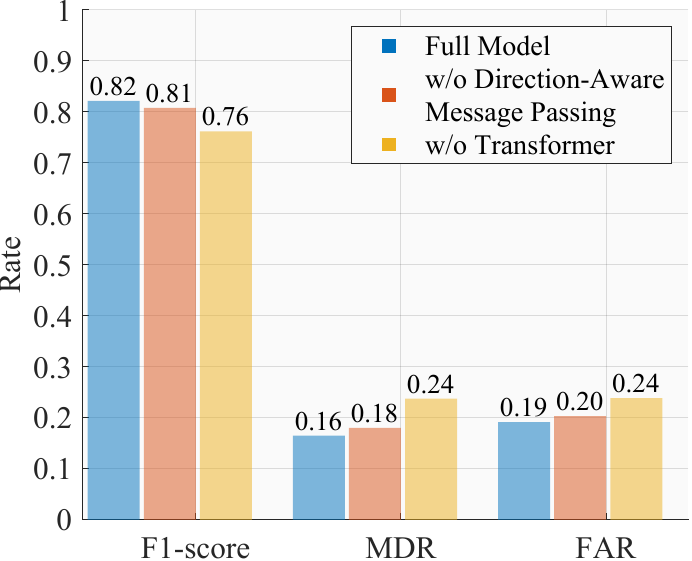}
		}

		\vspace{-3mm}

		\subfloat[]{%
			\includegraphics[width=0.48\linewidth]{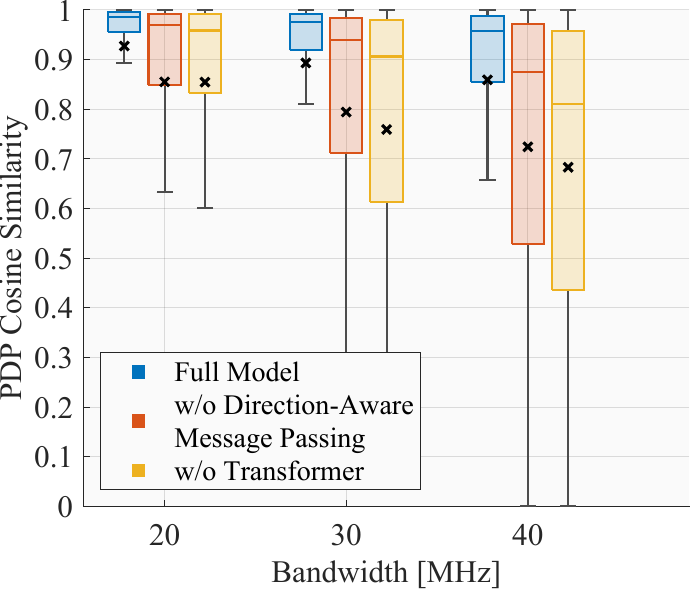}
		}%
		\hfill
		\subfloat[]{%
			\includegraphics[width=0.48\linewidth]{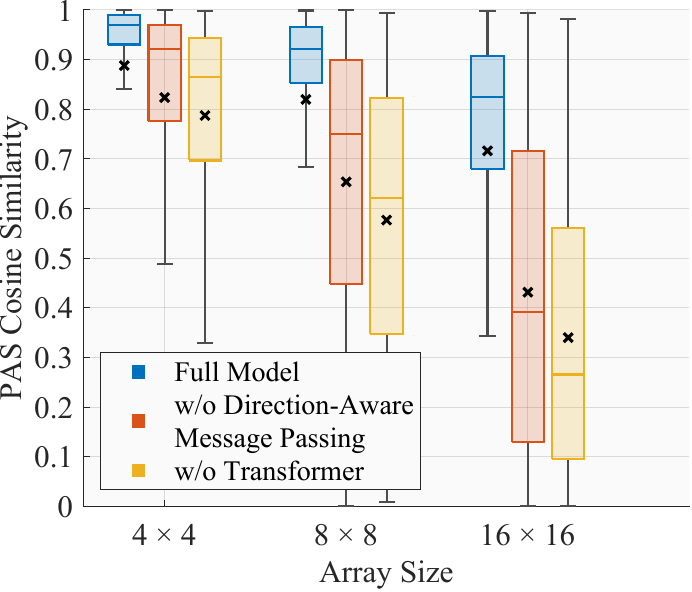}
		}

		\caption{Ablation study (subfigures (a), (c), and (d) are shown as boxplots, with black diamond markers denoting the mean values). (a) NMSE for delay, power, and angle estimation. (b) Path-detection F1 score, MDR, FAR. (c) Cosine similarity of PDPs under different bandwidths. (d) Cosine similarity of PAS under different angular resolutions. }
		\label{fig:ablation}
	\end{figure}

	To further validate the effectiveness of key components in the proposed network, two ablation studies are conducted to systematically analyze the roles of the direction-aware message-passing mechanism and the DETR-style decoding architecture in multipath parameter generation.
	First, while keeping the remaining network structure and training strategy unchanged, the direction-aware message-passing mechanism in the GNN-based environmental feature extraction module is removed. Specifically, the SH-based directional encoding and radiation capability computation are discarded, and a standard graph convolution layer is adopted for neighborhood feature aggregation, in order to evaluate the impact of directional constraints on multipath modeling performance.
	Second, the DETR-style multipath decoding module is removed, and a multilayer perceptron is employed to directly regress multipath parameters from the GNN-encoded features, aiming to investigate the importance of set-structured decoding in this task.

	The ablation results are summarized in Fig.~\ref{fig:ablation}. It can be observed that removing any key component leads to noticeable performance degradation across all evaluation metrics. In particular, after eliminating the direction-aware message passing mechanism, the generation of delay, angle, and power deteriorates significantly by more than 4\,dB, indicating the critical role of directional modeling in characterizing multipath propagation structures.
	Furthermore, when the DETR-style multipath decoding module is removed and replaced with an MLP, a more severe performance degradation is observed in multipath parameter generation. This result suggests that simple feedforward networks are insufficient to capture the complex correlations among multipath parameters, whereas the DETR-style decoding architecture, with its strong modeling capacity and ability to learn global dependencies, plays a crucial role in improving generation performance.

	\section{Conclusion}    \label{lab:conclusion}
	In this paper, we proposed WiPEM to establish an explicit mapping from physical propagation environments to channel multipath parameters, enabling the generated channels to be consistent with the underlying 3D environment.
	Therefore, the network provides physically consistent channel data that preserve fine-grained environment-dependent propagation information for integrated sensing and communications and AI-driven wireless systems.
		WiPEM combines simulation pretraining with measurement-data adaption for real-world MPCs generation.
		Its superior performance over generic environmental feature extractors demonstrates that simulation pretraining establishes foundational ability in extracting multipath-relevant environmental features and generating spatially consistent multipath parameters.
		Building on this foundation, fine-tuning on the first 30\% of the measurement trajectory achieves a path-detection F1 score of 0.72, with mean delay, power, azimuth, and elevation NMSEs of $-18.98$, $-17.07$, $-20.87$, and $-21.71$\,dB, respectively.
		Compared to the realistic channels, generated channels achieve a mean PDP cosine similarity of 0.971 at a bandwidth of 30\,MHz and a mean PAS cosine similarity of 0.857 observed by an $8\times8$ UPA.
		These demonstrate the effectiveness of WiPEM and its training strategy in accurately generating spatially consistent channel multipath parameters in real-world environments.

	\bibliographystyle{IEEEtran}
	\bibliography{reference}

\end{document}